# Extreme Longitudinal Thermal Conductivity and Non-Diffusive Heat Transport in Isotopic hBN

Cléophanie Brochard-Richard[1], Gaia Di Berardino[1], Etienne Herth[1], Chen Wei [1], Federico Panciera [1], Thomas Poirier[2], James H. Edgar [2], Bernard Gil [3], Guillaume Cassabois [3], Maria Luisa Della Rocca[4], Suman Sarkar [5], Nedjma Bendiab [5], Laëtitia Marty [5], Fabrice Oehler [1], Abdelkarim Ouerghi [1], Julien Chaste [1*]

[1]Université Paris-Saclay, CNRS, Centre de Nanosciences et de Nanotechnologies, 91120, Palaiseau, France.
2 Tim Taylor Department of Chemical Engineering, Kansas State University, Durland Hall, Manhattan, KS 66506-5102, USA
3 Laboratoire Charles Coulomb (L2C), UMR 5221 CNRS-Université de Montpellier, F-34095 Montpellier, France
4 Université Paris Cité, CNRS, Laboratoire Matériaux et Phénomènes Quantiques, F-75013, Paris, France
5 Université Grenoble Alpes, CNRS, Grenoble INP, Institut NEEL, F-38000, Grenoble, France.
* Corresponding author: julien.chaste@universite-paris-saclay.fr

**Abstract :**
We measure the temperature profile and investigate the thermal conductivity of suspended monoisotopic hexagonal boron nitride ($h^{10}BN$) heterostructures by combining suspended microbridge technique and Raman spectroscopy. The thermal conductivities exceed 1650 $W·.m^{-1}·K^{-1}$ at room temperature, significantly higher than in previous reports, highlighting the crucial influence of the measurement conditions on the experimental results. By including more data points, we refine our models beyond the accuracy of conventional approaches. Our results show a striking deviation of thermal transport from the classical diffusion regime described by Fourier’s law: while the temperature profiles are linear above 300 K, they become clearly nonlinear below this temperature, indicating a strong non-diffusive heat transport regime. This behavior underscores the need for a new theoretical framework to fully account for heat transport in two-dimensional materials. Ultimately, our findings pave the way for innovative heat dissipation technologies and challenge conventional paradigms in nano-heat engineering. This study establishes a practical framework linking Raman-based temperature mapping, the number of measurement points, and thermal simulations to reliably determine the in-plane thermal conductivity of 2D materials.

---

## Introduction

Efficient thermal management at the nanoscale is crucial to the performance and reliability of electronic and optical devices. This requires both highly effective thermal conductors and insulators, each serving distinct roles in heat regulation [1] and energy conversion.[2–4]. Materials with excellent thermal conductivity and poor electrical conductivity are key to efficient heat dissipation, which is mainly conveyed by phonons [1]. Among them, diamond, boron arsenide, and cubic boron nitride are promising candidates for next-generation CMOS heat spreader[5] or thermal rectifiers [6], as they offer innovative solutions for thermal regulation in modern nanoelectronics.

Materials with high structural anisotropy offer exciting prospects as heat spreaders, as exhibited naturally within two-dimensional (2D) materials or 2D van der Waals (vdW) heterostructures. Their structural anisotropy is reflected in their thermal transport properties between the in-plane thermal conductivity $k_{2D}$ and out-of-plane directions with thermal conductivity $k_{\perp}$.[5] Graphene and thin graphite films are remarkably high 2D in-plane thermal conductors up to 5000 $W·m^{-1}·K^{-1}$, mostly due to their exceptionally long phonon mean free paths. Meanwhile, $k_{\perp}$ in some engineer two-dimensional heterostructures can be as low as 0.009 $W \cdot m^{-1} \cdot K^{-1}$,[7] which is close to perfect thermal insulation and comparable to xenon gas. Among 2D materials, hexagonal boron nitride (hBN) holds a special position, as it combines efficient electrical insulation (with a bandgap of 6 eV) [8] and high $k_{2D}$ (1000 $W \cdot m^{-1} \cdot K^{-1}$) [9].

Nonetheless, in 2D material, different intriguing phonon transport regimes that deviate from the classical Fourier law emerge at low dimensions and within specific temperature windows. [10–12] Notable examples include the prediction and experimental observation of phonon second sound, [13,14], Knudsen minima [15,16] or thermal rectification [6]. quantized thermal conductance,[17] and coherent phenomena such as phonon interference and localization. An intriguing non-Fourier heat conduction regime is the hydrodynamic phonon transport[18]. In this regime, the thermal conductivity $k_{2D}$ is no longer an intensive property of the material. Instead, $k_{2D}$ is defined at the local level, and depends on the sample length and width leading to a major challenge for experimental studies [5,13,19].

Despite these advances, direct and quantitative mapping of thermal transport in 2D materials remains highly challenging. Most Raman-based measurements rely on optical heating, which requires precise knowledge of the absorption coefficient and often leads to large uncertainties in the extracted conductivity values. The source of heat is also the same as the temperature lecture which limit temperature mapping. Furthermore, very few studies have directly measured spatial temperature profiles along suspended samples subjected to a controlled thermal gradient. In this work, we introduce a custom-built thermal characterization platform that combines Joule-heated microheaters, providing a well-defined and tunable heat flux, with spatially-resolved Raman thermometry cartography. It thus provides a unique capability to quantitatively probe non-Fourier and hydrodynamic phonon transport in monoisotopic hBN or other 2D materials. To advance our understanding of non-classical phonon transports regimes, community must be capable of measuring local thermal conductivity with high precision. The comparison between 2-point and 6-point measurements highlights the minimum conditions required for a reliable modeling of heat transport in 2D materials. This framework provides practical guidance for determining when a simplified approach is valid and when a full temperature mapping is necessary. The methodology can thus serve as a reference for future thermal conductivity studies in graphene and related heterostructures

While most thermal conductivity studies have been on hBN with the natural distribution of boron isotopes (which is 20% $^{10}B$ and 80% $^{11}B$), several have examined the thermal conductivity of monoisotopic hBN, material containing either ~100% $^{10}B$ or $^{11}B$ isotope [20,21]. Monoisotopic $h^{10}BN$ has a higher thermal conductivity, since the isotopic disorder is eliminated and is ideal material for the study of hydrodynamic regime of heat transport .[22] We establish a more comprehensive framework for describing longitudinal heat transport in monoisotopic hBN, to bridge the gap between theory and experiment.

# Results

Optical methods for temperature measurement at the nanoscale include radiation [23,24], Raman spectrometry [7,25–28], thermoreflectance [29]and pump probe experiments[13,14] . Electrical approaches such as thermocouples [30], thermoresistive sensors, and electrical noise thermometry [31] offer alternative strategies for temperature measurement.

In this study, we investigate the thermal conductivity of a suspended 2D vdW heterostructure based on monoisotopic $h^{10}BN$ and $WSe_2$ by accurately mapping its temperature profile. This requires a finely controlled heat flow and a precise mobile temperature sensor with sub-micrometer spatial resolution.

Such thermal mapping of a nanoscale device under heating conditions is a major challenge for conventional techniques. To overcome these challenges, several advanced techniques are available, such as EELS [32,33] or SThM [34,35] In addition, mechanical techniques utilize thermal expansion, mechanical vibration[36,37], mechanical noise thermometry or vibrational bolometry. [38] Regardless of the method, temperature sensitivity or spatial resolution, comprehensive experimental calibrations are always essential to ensure accuracy and reliability.

These challenges are amplified for out-of-equilibrium experiments with high thermal gradients, where thermal transport can be atypical. [39] In the out-of-plane direction of 2D materials, temperature differences can be tens of degrees Celsius.[40] In plane, Joule heating of a suspended 2D material can reach lateral temperature gradients of several thousands of degrees per micrometer [23,24], however, heat transport is generally governed by hot electron thermal emission, excluding phonon transport.[23,24]

To achieve high spatial resolution of lateral phonons transport, a few studies have combined both local thermometry maps with fixed and independent heating sources using microheaters as described in ref [41]. In our study, the heated region is an extended zone, a silicon cantilever, controlled by electric Joule heating. Temperatures were mapped optically by Raman spectroscopy over the entire device area.[42] This method allows thermometry and heat flux measurements, in two-point, four-point and even N-point configurations. From these measurements, we extrapolate high values for the thermal conductivity of hBN. Moreover, heat transport deviates remarkably from the conventional diffusive regime postulated by the Fourier's law, since the expected linear temperature gradient evolves to more complex profiles depending on the experimental parameters.

The experimental set-up, shown in Figure 1a, consists of a thin 2D van der Waals heterostructure (2D vdW-HS) made of $WSe_2$/hBN, suspended between two silicon (Si) cantilevers. The image is done with open source Blender software. The Si cantilevers fabrication has been described in a previous work.[43,44] The two small constrictions on each cantilever act as electrical and thermal resistors. Each microheater is fixed to the silicon substrate and thermalized by the thermal bath at temperature $T_{\text{bath}}$. When an electric current pass through the left microheater, the resulting Joule heating increases the temperature of the thick section of the microheater uniformly between the two constrictions to the temperature $T_{\text{hot}}$. The $WSe_2$/hBN is suspended across a 9 µm gap between the two microheaters, as shown in Figure 1b for the sample HS1. Herein, the hBN flake is 126 nm thick and the cantilevers are 3.5 µm thick. We developed a specific transfer method, with a suspended film of PPC, for this delicate step which is described in Supplementary Information.

In the conventional Fourier heat transport regime, the heat flux Q through the 2D vdW-HS between the hot and cold microheaters is determined by the thermal conductivity of the material k and the temperature difference, $\Delta T_{\text{2D}} = T_{\text{hot}} - T_{\text{cold}}$, according to Fourier's law $\mathbf{Q} = -k\boldsymbol{\nabla}\mathbf{T}$

In a first approximation, we can describe the 2D vdW-HS as a membrane of length $L$, width $W$ and thickness t with uniform thermal conductivity $k_{\text{2D}}$. The corresponding thermal impedance is simply defined as $\mathrm{Z_{2D} = L/(W \cdot t \cdot k_{2D})}$. Similarly, the cold cantilever has a thermal impedance $Z_{\text{ref}}$ which is related to the conductivity of silicon $k_{Si}$. If $k_{Si}$ and $Z_{ref}(k_{Si})$ are known, $k_{2D}$ can be extracted from temperature measurements. The same heat flow $Q$ is passing through the two-thermal impedances connected in series (Figure 1c). As with a standard electrical voltage divider, the measurement of $\Delta T_{2D}$ and $\Delta T_{ref} = T_{cold} - T_{bath}$ provides a value of $Z_{2D}(k_{2D})$. In our case, finite element modeling was required to establish properly $Z_{2D}(k_{2D})$ and $Z_{ref}(k_{Si})$, because of the non-ideal shapes in our sample.

The temperature along the device was measured by Raman spectroscopy. We have meticulously calibrated the temperature for each material, see Supplementary Information.

Heat is generated by one of the microheater (the left one in Figure 1b). Figure 1d shows the Raman spectral response of the LO peak around 520 $cm^{-1}$ for the left silicon microheater, as a function of the applied electrical input voltage V on the microheater, while the set-up is at ambient temperature. At the maximum power of 26 mW ($V$ = 6 V), the first order Raman Si peak was strongly shifted and from this we estimated a corresponding temperature increase of 238 K. The thermal bath temperature, $T_{bath}$, is the temperature of the left microheater when $V = 0\text{V}$. During the heating experiments, this temperature can be measured experimentally by Raman thermometry by probing the Si substrate close to the cantilevers. This temperature remains constant at $T_{bath}$ when the microheater is subjected to Joule heating in our experimental range.

We also check whether heat losses by thermal radiation and convection, from the hot to the cold cantilever, due to the low pressure in the measuring cell ($10^{-4}$ mbar), stay marginal, presented in Supplementary Information.

In every material, the Raman peak frequency $\omega$ is not only temperature-dependent, but also depends on the strain or doping. For 2D materials such as graphene or $MoS_2$, each contribution can be quantified by constructing a diagram that carefully follows a selected Raman peaks positions [45,46]. Here, we extend this concept to 2D vdW HS of hBN and $WSe_2$.

In HS1 sample, the monoisotopic hBN flake is 100 times thicker than the $WSe_2$ and expected thermal conductivity of the hBN is 20 times higher. In supplementary Information, modulated thermoreflectance measurements were conducted on supported natural and isotopic hBN. The thermal conductivity is almost double for the isotopic case, in accordance with previous report on graphene. [47] The thermal transport is dominated by hBN and the $WSe_2$ is used as a thermal probe. To corroborate this assumption, we have proceeded to multiple analyses presented in supplementary information. In Figure 1e. we analyze the experimental Raman peak positions of the $WSe_2$ $A_{1\text{g}}$ peak around 249 $cm^{-1}$ and the $E_{2\text{g}}$ peak of $h^{11}BN$ around 1356 $cm^{-1}$, along a suspended heterostructure, referred as HS3. It is measured under an out-of-equilibrium temperature with a controlled thermal gradient across the device. The data points follow two different trends representing either a pure mechanical deformation or a pure thermal heating (black lines). The deformation coefficients are extracted from the literature[48–50] and the temperature coefficients are determined experimentally. From this, the strain and the temperature were extracted. The strain variation along our device is quantitively below 0.1% and the Raman peak shift of $WSe_2$ due to strain is negligible. The alignment of the $WSe_2$ and hBN Raman shifts along the calibration curve confirms that $WSe_2$ Raman modes reliably track the hBN temperature even under high-gradient, nonequilibrium regimes. The $WSe_2$ Raman spectrum was easier to measure and is therefore employed as an ideal thermometer for hBN. The accuracy of this hypothesis is supported in the Supplementary Information by measuring multiple points in diverse experimental contexts. In the region in contact with the microheater, hBN is sandwiched between Si and $WSe_2$ and the three materials were thermally anchored.

**Two-point thermal conductivity measurement**. To determine the thermal conductivity requires measuring at least two temperatures: $T_{hot}$ and $T_{cold}$ as in ref [7]. In our case, these readings must be complemented by the measurement of the reference temperature, $T_{bath}$. This method was used to experimentally determine the thermal conductivity of the thin graphite membrane shown in Figures 2a and 2b. Here the graphite membrane is used as a test-bed 2D material where probing the proposed method. We apply a Joule heating power $P$ = 5.6 mW and we set the bath temperature to $T_{bath} = 146.15\text{K}$. The temperature differential $\Delta T_{2D}$ between the two measurement points was about 30 K, ($T_{hot} = 251.15\text{K}, T_{cold} = 221.15\text{K}$. The temperature difference $\Delta T_{ref}$ between the cold area and the bath is much larger, indicating that the graphite exhibited a higher thermal conductance than the silicon arm. The heat flow is well described by the thermal equivalent circuit shown in Figure 1c, thus we can determine the values of $\text{k}_{\text{2D}}$ and $\text{k}_{\text{Si}}$ from our measurements. To determine the numerical value, we perform finite element simulations (Comsol) of the heat flow based on the actual geometry of the sample. The only free parameters were the silicon thermal conductivity $k_{Si}$ and the graphite thermal conductivity $k_{2D}$.

Figure 2a shows the effect of $k_{Si}$ on the 2D membrane temperature at fixed $k_{2D}$. There is an uniform temperature shift of the temperature profile ($\Delta T_{2D}$ near constant, variable $\Delta T_{ref}$). Alternatively, an increased $k_{2D}$ reduces the temperature gradient across the membrane (i.e. smaller $\Delta T_{2D}$). With this methodology, we obtained the best fit value for $k_{2D} = 2800 \pm 700\text{W}.\text{m}^{-1}\text{K}^{-1}$. In Figure 2c, we report a non-exhaustive list of the thermal conductivities measured on graphene and graphite. Our value agrees with the average literature value for the samples based on the suspended membranes and confirming the experimental approach. The temperature noise was determined for the different materials from a statistical analysis of the Raman spectra at different regions of the samples under constant conditions and temperature (see Supplementary Information). The temperature standard deviation is $\delta\text{T}_{\text{Si}} = 3\text{K}$ for silicon, $\delta T_{WSe2} = 5\text{K} - 8\text{K}$ for $WSe_2$, depending on the method, and $\delta T_{\text{Gr}} = 3.5\text{K}$ for graphene. The signal is significantly above the experimental noise. Note also that the silicon and graphite temperature are similar, indicating a good thermal anchoring.

To further refine the experimental approach and ensure the reliability of our thermal conductivity measurements, we adopted a multi-point measurement strategy. This method provides a more comprehensive assessment of the temperature distribution and reduces the uncertainties related to local variations, contact resistance and anisotropic heat transport.

**Six-point thermal conductivity measurement**. When the thermal contacts impedances are not negligible (for example in the ballistic regime), a four-point configuration measurement of the thermal conductivity is required. Even in this framework, additional parameters can lead to discrepancies between the model and the experiment. These include the temperature dependence of $k_{2D}$, the anisotropy and the out-of-plane component of $k_{2D}$, the large thermal contact area and the complex geometry of the sample. Note that the required temperature measurements quantity increases with the complexity of the system.

As verified through full temperature mapping, Figure 3a,3b and 3c, only six measurement points are sufficient to accurately reproduce, with COMSOL, the experimental temperature profile across the entire sample when the system operates within the classical heat transport regime. Increasing the number of sampling points does not significantly improve the fit quality or the extracted thermal conductivity This finding provides a practical guideline for optimizing Raman-based thermal measurements, emphasizing the balance between experimental efficiency and physical accuracy. All details about the extraction of thermal conductivity, from these temperatures are presented in supplementary information, section S8 to S11. Basically, we minimized the parameter $\Sigma\Delta T^2 = \sum_{points}(T_{mes} - T_{sim})^2$ with simulated $T_{sim}$ and measured temperature $T_{mesured}$ and a strict conditions for each point with $(|T_{mes} - T_{sim}| < \delta T)$.

Figures 3a,3b and 3c illustrates the temperature cartography along the sample presented in Figure 1b, with $T_{bath} = 109\text{K}$ and $P = 4.6\text{mW}$. In Figure 3c, the red dots and orange line correspond to the temperature data and the simulations, for $WSe_2$, respectively. The error bar was calculated using a mean value derived from five data points in the cross-section. The uncertainty on the $WSe_2$ temperature is higher in the supported region due to a lower Raman intensity (supp. Information S14). The black dot and the grey lines represent the data for Si. The temperature of the cantilever in the hot (cold) state is 235 K (219 K). The difference is 16 K, which is slightly higher than the difference $\Delta T_{2D} = 12\text{K}$. There is a temperature gradient in the 2D heterostructure. In this case, the thermal contact resistance is low but non-negligible, thereby justifying a four-point measurement. In the COMSOL simulation, the interface is represented by a thin layer (100 nm) at the interface between two materials, with conductivity $k_{interface}$. Given the considerable dimensions of the interface and the complicated nature of the sample, it remains a challenge to find a final solution in phase space ($k_{2D}$, $k_{Si}$, $k_{interface}$). Two additional measurement points are thus required, located at a greater distance from the 2D material, as indicated by the black circles in Figure 3c. By using a total of six measurement points (black circle in Figure 3a), we determined the in-plane thermal conductivity of the heterostructure for sample HS1 was $k_{2D} = 1650 \pm \begin{matrix} 550 \\ 350 \end{matrix} \text{W} \cdot \text{m}^{-1}\text{K}^{-1}$. For all samples, $k_{Si}(300\text{K}) = 124 - 156 \text{ W} \cdot \text{m}^{-1}\text{K}^{-1}$ agreeing with the literature value $(140 \text{ W.m}^{-1}\text{K}^{-1})$ [51,52]. Figures 3a and 3b illustrate the temperature mapping of the two cantilever structures, derived from the data and the simulation, respectively. The temperature gradient along the structure is clearly visible and non-trivial. There is a perfect match between the experiment and the model, which justifies a Comsol simulation and a minimum of six measurement points, only the coldest part of the sample is difficult to reproduced within few degrees. We demonstrate in the supplementary information, that the measured temperature profile is not affected by residual strain (S5), laser probe heating (S4) and we proceed to analyses and discussion, with uncertainty analyses, along the supplementary information for microheater and 2D thermal conductivities (S6, S8), temperature dependence of the thermal conductivity (S9) the hBN out-of-plane thermal conductivity (S10), or interfacial thermal resistance (S11).

As shown in Figure 3d, our value for $k_{2D}$ of about $1650 \pm 550/350 \text{ W} \cdot \text{m}^{-1} \cdot \text{K}^{-1}$ represents a high value of thermal conductivity compare to the literature with $k_{2D} = [630 \pm 90/65,\ 585 \pm 80, 751 \pm 340, 1009 \pm 313\,] \text{ W} \cdot \text{m}^{-1}\text{K}^{-1}$ [53,54,55,9]**.** Recent studies have shown that the thermal conductivity of van der Waals materials strongly depends on whether the samples are supported or suspended, their isotopic purity, thickness, and the measurement temperature, see supplementary information section 12. Suspended samples generally exhibit conductivities two to three times higher than supported ones (figure 2c), while isotopically enriched hBN and graphene show up to a twofold increase compared to natural materials[47]. Measurement over larger flakes improve the thermal conductivity within the context of the hydrodynamic regime in 2D material.[12] Thicker flakes also tend to display higher conductivities, [56] contrary to earlier assumptions for monolayers, it is still a debate. In our measurements, the exceptionally high value of $k_{2D}$, in HS1, even compared to HS2, is consistent with these trends, reflecting a favorable suspended configuration and high material quality. Since the sample is hBN, an insulator, covered with a monolayer of $WSe_2$, the electric current is only heating the first microheater and we assume that the extracted thermal transport is purely due to phonons.

In the simulation, we optimized the value of $k_{interface}$ equal to $1.4 \text{ W.m}^{-1}\text{K}^{-1}$for a corresponding interface thickness of 100 nm. The thickness is optimized to speed up the calculation and does not affect the results. The out-of-plane conductivity of hBN was $5\text{W.m}^{-1}\text{K}^{-1}$, with a value extracted from literature (see Supplementary information). The found value is confirmed by measurements on the following sample, named HS2.

**From a classical transport with linear temperature profile…** In this section, we describe the heat transport and thermal conductivity by using an increasing amount of temperature data, and mapping the temperature profile along the 2D material. This approach raises a key question: how much additional insight into the thermal properties can be gained beyond the conventional two- or six-point configuration? To improve the signal-to-noise ratio, we maximize $\Delta T_{2D}$ by measuring a thinner sample with higher thermal impedance. The temperature profile along the vdW-HS for the HS2 sample (22 nm thick) , was obtained at $V$=8 V as seen in Figure 4a. Several important conclusions can be drawn directly from the data. The measured $\Delta T_{2D}$ reaches 216 K over a sample length of 8 µm. To the best of our knowledge such temperature gradients has been scarcely reported in the literature [23,24], and is unique in a 2D electrical insulator. Figure 4a shows the raw data and represents a straightforward conversion of the Raman peak position to temperature for each material, without consideration of mechanical deformation. This result validates our measurement methodology, as the temperatures measured for $WSe_2$ and Si are well aligned at the contact region. Furthermore, it provides additional confirmation of low contact thermal resistances and validates the absence of deformation in the structure. A homogeneous tensile extension or compressive strain applied to a two-dimensional material induces a shift in the Raman signature relative to silicon, which is absent in Figure 4a. The thermal gradient across the suspended heterostructures is quasi-linear, akin to the description of the Fourier regime, and exhibits a temperature dependence of $k_{2D}$ as $k_{2D}(T) = CT^{\alpha}$. where $C$ and $\alpha$ are fitting coefficients. The exponent $\alpha$ is close to 0, between 0 and -1 which allows a classical treatment of the data in the following analysis analogous to HS1. Both dependence $\alpha$=-1 and $\alpha$=0 have been compared by simulation and it does not affect the extracted thermal conductivity (See supplementary information S9). Again, modeling with Comsol, we fitted our data with $k_{2D} = 1180 \pm 150\text{W.m}^{-1}\text{K}^{-1}$ (corresponding to $\alpha$=0). As the temperature difference is large, it is necessary to introduce a temperature dependence of $\text{k}_{2\text{D}}$ in the Comsol data analysis. Moreover, our data best fit with an out-of-plane thermal conductivity of $5 \text{ W.m}^{-1}\text{K}^{-1}$ in agreement with literature (see Supplementary Information).

**… to a non-classical regime.** Surprisingly, another phenomenon occurs, visible in Figure 4b to 4g when we reduce the applied bias and thus the temperature of the hotspot. The temperature gradually changes from linear to non-linear. The effect is maximum at $V$= 6.5 V and 7 V where $\Delta T_{2D}$ equals to 140 K and 120 K respectively. In some flake areas, the temperature remains almost constant and then decreases sharply over a few micrometrers, with a slope being steeper than in the $V$=8 V case. At $V$=6.5 V, the measured temperature along the suspended 2D is even colder than that of the contact. In this case, the phonons transport can no longer be described by the classical Fourier law. As the heat flow is expected to be the same at each position and the temperature gradient is no longer constant, this indicates that the thermal conductivity cannot be defined as an intensive property of the material. In this picture, we can only define the Fourier law locally $k_{2D}(T,x)$, where $x$ is the longitudinal axis. This unusual regime disappears when $V$ < 4 V. At $V$= 0 V, Figure 4b, the temperature is constant, and used as a reference. This confirms that the temperature variation was due to heating. It was possible to see a small non-linearity in the Figure 3a for HS1 but it is close to the noise. In Figure 4c to 4g, for clarity, small global offsets were applied to the 2D temperature in order to align it with the silicon temperature (5 K in average, 15 K at maximum). Anyway, this correction does not affect our interpretation.

In Figure 5a, the configurations of the microheater and the reference have been reversed in data acquisition on sample HS2, resulting in an opposite direction of the heat flow with respect to the configuration used in Figure 4. In both the linear and non-linear regimes, the temperature profile was symmetric with respect to the center of the suspended two-dimensional material. This measurement supports the idea that the nonlinearity is due to unusual thermal transport in the 2D flake and not to a localized defect. In Figure 5a, the temperature of the silicon microheater at 11 µm (grey), for the reversed heat-flow case, was estimated with higher uncertainty and position due to missing data. Figure 5b shows three measurements at different $\mathrm{T_{bath}}$ values, with the same $\Delta T_{2D} = 125\mathrm{K}$. As $T_{bath}$ increases, the non-linearity decreases, indicating that it is not uniquely related to the variation of $\Delta T_{2D}$. So far, the temperature profile has been measured along the longitudinal direction ($x$-axis). In addition, the experimental set up enables the temperature measurement along the transverse direction ($y$-axis). Figure 5c shows the temperature measurement along the $y$-axis in a third sample, referred to as HS3. For this sample, it was possible to resolve directly the Raman peak of the hBN flake with reasonable accuracy within a reasonable integration time and to optically separate strain and temperature, as shown in Figure 1e. There is a pronounced temperature variation in the region of the sample close to the cold electrode along the transverse direction, which has a nearly parabolic profile. In the center of the suspended flake, the temperature is about 318 K, while at the edges, it rises to 393 K - 423 K. This measurement further confirms a deviation from the classical heat transport regime in the suspended hBN samples.

# Discussion

Considering previous works and theoretical expectations for thermal transport in isotopic hBN, together with the range of measured temperature in our experiment (between 125 K and 325 K in Figure 4e and 4f), we expect the sample to exhibit phonon transport regime in the Ziman one. In this regime, the coefficient α is close to -1 ($k_{2D}(T) = CT^{\alpha}$ and normal scattering events dominate over non-negligible Umklapp scattering events. Due to the noise limit of our measurements, this is not clear in Figure 4c where α is varied between -1 and 0. We do not expect to reach the Poisson regime at lower temperatures where α is positive (below 100 K) and even less the Casimir regime, at low temperatures, where phonons are considered ballistic and the mean free path is of the same order of the sample lenght, i.e. 8 µm in our case. Notably , the heat transfer was ballistic in suspended nanowire [42] with a similar approach. It results in a different behavior compared to results in Figure 4.

However, it is important to discuss the observed nonlinear temperature profile with respect to these different thermal transport regimes without considering the temperature range. In the ballistic regime, a phonon moves along the 2D material without interactions in both directions, and the temperature remains constant. A temperature drop occurs at the contact point, which is symmetric to the two contact points due to symmetry and convention.[42] In this coherent regime, effect of resonances and oscillations can appear (e.g. Max-Zhender interferometer, Fabry-Perot cavity…). This raises many questions. The most important one is whether it is possible to measure the temperature of a ballistic phonon without interactions with Raman spectroscopy, in this case where the local temperature measurement is more related to a local thermal bath of phonons. Raman thermometry assumes local thermal equilibrium between optical and acoustic phonons via mainly thermoelastic effect. In our configuration, this condition is satisfied, as with the calibration itself (see supplementary information section 3) and as demonstrated by the identical temperature evolution of $WSe_2$ and hBN Raman peaks, confirming strong interlayer thermal coupling. The method remains valid in the diffusive and hydrodynamic regimes but may become limited in the ballistic regime, which is expected to occur only below ~100 K in 2D materials.

A second question concerns the existence of oscillating thermal transport in such a system. [57]

Between the classical phonon transport regime at high temperatures and the low-temperature regimes, the hydrodynamic regime dominates. Nonlinear behaviors could result in local variations in thermal conductivity. This empirical approach fits well with the hydrodynamic regime framework, even if the experimental observations remain to be defined quantitatively. The hydrodynamic regime was introduced in the 2D by solving the Peierls Bolzmann equation with the Callaway approximation [11,58] One approach to account for normal phonon interactions is to integrate the group displacements, with a group velocity of the phonons within the Brillouin zone. This model was not sufficient to describe the contribution of the collective effect of phonons in the 2D [12] but it describes the second sound of phonons in 2D material.[11] Again, it is difficult to quantitatively evaluate this notion in our sample, but it must introduce the interference of the wave packets at the interfaces and static oscillations of temperature along the sample.

We have developed a state-of-the-art experimental platform that combines confocal Raman thermometry with microheating-based thermal control to study the thermal conductivity of suspended two-dimensional materials where heat transport is inherently localized. This approach was made possible by an advanced 2D material transfer technique that enables precise placement of 2D materials on suspended microheaters. Using a rigorous temperature calibration, we demonstrated that suspended monoisotopic $h^{10}BN$ [59] exhibits a remarkably high in-plane thermal conductivity $k_{2D}$ of 1650 ±550 $W.m^{-1}.K^{-1}$ at room temperature, exceeding previously reported values. This exceptional thermal performance is directly related to the large suspended sample geometry and isotopic purity, which reduces phonon scattering. Beyond the conventional two- and six-point measurements, we adopt a multipoint temperature mapping approach that has revealed fundamental deviations from the classical Fourier transport regime. The nonlinearities in the temperature profile of the suspended hBN are striking, a signature of unconventional phonon transport mechanism. These results are obtained across different measurement conditions and open new avenues for investigating exotic thermal transport phenomena, such as the hydrodynamic regime in 2D materials. Our results support the use of 2D material as next generation of thermal logic components, analogous to their electronic counterparts, such as thermal rectifiers, diodes and logic gates, where non-trivial thermal transport can play a fundamental role. To accelerate this transition, further progress in both theoretical modeling and experimental investigation of thermal transport at the nanoscale is essential. These advances are a crucial step towards using heat as an active degree of freedom in future device architectures.

# Methods

**Set-up:** All measurements are performed in a modified Linkam cell under vacuum ($10^{-4}$ mbar) and at a low temperature achieved by liquid nitrogen cooling. The optical window of the Linkam cell was used to perform all Raman spectroscopy measurements using high resolution spectrometer (HR evolution spectrometer, 532 nm laser, Horiba). In our standard experimental procedure, heat was generated by Joule heating one of the microheater, establishing a stable temperature gradient across the suspended membrane. The temperature gradient over the 9 μm wide suspended region exceeds 30°C/μm, ensuring precise thermal characterization.

**Sample fabrication:** The suspended 2D material consists of either thin graphite flakes or a vertical $WSe_2$/hBN heterostructure. The monoisotopic $h^{10}BN$ crystalline flake was grown by precipitation from a molten metal solution. The thicknesses of all materials ($WSe_2$, hBN, graphite) are confirmed by Raman spectroscopy and atomic force microscopy prior to membrane fabrication. The hBN and graphite materials are mechanically exfoliated layers of pure bulk crystals. The $WSe_2$ is obtained from a uniform monocrystalline $WSe_2$ flake (1L to 3L thick) grown on $SiO_2$/Si by chemical vapor deposition. The $WSe_2$ is picked up using a water droplet with a polypropylene carbonate film (PC) and stacked vertically over the hBN layer. The resulting $WSe_2$/hBN vdW heterostructure was cleaned with acetone and annealed at 300°C in a low-pressure oven. The vertical $WSe_2$/hBN 2D vdW-HS was picked up again to be suspended across the gap between the two silicon cantilevers.

**Raman calibration:** Several calibrations have been be carried out before actual measurements. In particular, the laser power must be carefully tuned using calibration experiments to eliminate any heating effects caused by the laser itself. In Raman thermometry, we track a specific Raman line frequency, $\omega(T)$, as a function of temperature, $T$. In a first approximation, $\omega(T)$ can be expressed as $\omega(T) = \omega_0 + \chi T$. The reference temperature is that of the ambient environment ($T_0$=293°K) and during calibration the whole Linkam cell is heated uniformly and its temperature is measured via a PT100 sensor soldered on the sample holder. In this way we calibrate the Raman thermometry $\omega(\mathrm{T})$ and adjust the laser power to avoid any laser-induced heating. To complete the calibration, an additional measurement is performed to determine the temperature from the ratio between the Stokes and anti-Stokes intensities of the Si Raman LO peaks which provides another independent temperature value. From these results we estimate the Raman thermal coefficients $\chi$ of -0.0106 $cm^{-1}.K^{-1}$ for $WSe_2$, -0.0192 $cm^{-1}.K^{-1}$ for Si, -0.0105 $cm^{-1}.K^{-1}$ for graphite and -0.0157 $cm^{-1}. K^{-1}$ for $h^{10}BN$.

**Optical strain and temperature separation in a vdW HS:** In our 2D vdW HS, the thickness ratio of the monoisotopic $h^{10}BN$ to $WSe_2$ $t_{hBN}/t_{WSe2}$ is more than 100 and the in-plane thermal conductivity ratio $k_{hBN}/K_{WSe2}$ is at least 20. Under stationary conditions, we can therefore assume that the heat flow in the 2D vdW HS is mainly via the isotopic hBN. This means that at each location of the membrane, the main heat source for the $WSe_2$ monolayer (0.6 nm thick) is the much thicker hBN support layer. The same is true for the mechanical stress in the 2D vdW HS, which is dominated by the response of the hBN material due to its much highest conductivity, relative thickness, Young Modulus and bending stiffness compare to WSe2. We can assume here that any compression, stretching or bending of the hBN is fully transferred to $WSe_2$, and we neglect any mechanical sliding between hBN and $WSe_2$ in the 2D vdW HS.

Based on these assumptions, we consider that the $WSe_2$ is subjected to the same strain and temperature than the underlying hBN. To validate this, we analyze the experimental variations of the $A_{1g}$ and $E_{2g}$ peaks of $WSe_2$ and hBN, respectively as shown in Figure 1e . During this experiment, the 2D vdW HS was subjected to a controlled heat flow from the hot to the cold microheaters. The data points follow two different trends representing the regions of the 2D vdW HS that are mainly affected by either mechanical deformation or thermal heating.

In the mechanically deformation zone, the relative frequency shifts of the hBN and $WSe_2$ lines were strictly governed by strain-induced compression. Assuming a small strain, $\varepsilon$, in linear region, the points align on a characteristic slope determined by the ratio of mechanical Raman shift parameter $\chi m$, with $\omega(\varepsilon) = \omega_0 + \chi m \varepsilon$. This slope can be estimated from tabulated data in literature, represented as black line, and we find that the corresponding zone in our diagram corresponds to a total strain variation of about 0.1% This quantifies the residual strain in the 2D vdW HS, which remains minimal due to the suspended geometry. Such absence of strong deformations is further confirmed by additional AFM and optical measurements, see supplementary information.

In the zone mainly subjected to temperature variation, the relative frequency shifts of the hBN and $WSe_2$ lines follow a linear trend governed by temperature variations. The corresponding points align on another line, with $\omega(T) = \omega_0 + \chi T$. The corresponding black lines are drawn in Figure 1e.

Overall, there is good general agreement between the Raman data and this simple model. For the selected Raman lines and materials, strain has a strong effect on the hBN peak position, while temperature is the main contributor to the $WSe_2$ peak position.

**Data avaibility:** The data that support the findings of this study are available from the corresponding author. They are no restrictions to accessing data. The Comsol simulation are provided in the supplementary information section.

**Supplementary material:** It includes additional data as calibration, uncertainty, multiple parametric dependence, and references

**Acknowledgments:** We thank Anis Chiout, Jérôme Saint-Martin and Michele Lazzeri for fruitfull discussion. The work was supported, by French grants ANR ANETHUM (ANR-19-CE24-0021, J.C.), ANR Deus-nano (ANR-19-CE42-0005, J.C.), ANR 2DHeco (ANR-20-CE05-0045, J.C.), ANR Comodes (ANR-22-CE09-0021, J.C.)), ANR ELEPHANT (ANR-21-CE30-0012-01, J.C.), and (ANR-22-PEXD-0006, J.C.) FastNano project, as well as the French technological network RENATECH, J.C.. Support for the monoisotopic hBN crystal growth and was provided by the USA Office f Naval Research award N00014-22-1-2582 (J.H.E.)

**Authors contribution statements:** J.C and A.O. initiated the work. C.B.-R. fabricated the 2D heterostructures, developed the soft 2D transfer and did the measurements with calibration. C.W and F.P. fabricated the microheater. T.P. and J.H.E have growth the isotopic hBN samples with the help of B.G. and G.C.. G.D.B and F.O. growth the CVD WSe2 flakes. M.L.D. proceeded to the thermal reflectance measurements. C. B.-R., S.S., N. B. and L.M. are responsible for the graphene sample and measurements. C.B.-R., J.C. and E.H. did the PDMS 2D stamp and sample preparation. J.C. guided the research and wrote the manuscript with the input from all the authors.

**Competing interest Statements:** The authors declare no competing interests

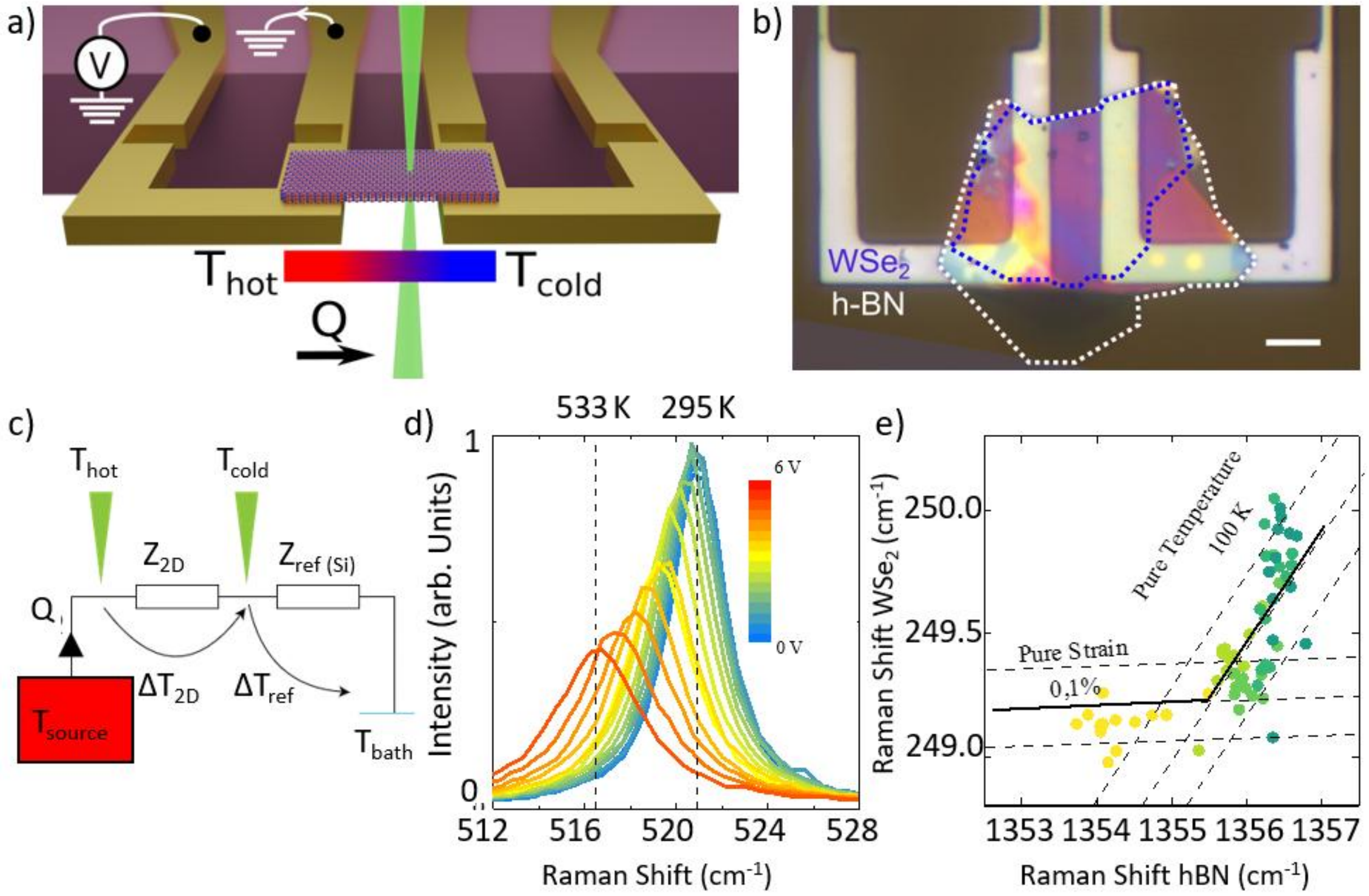

Figure 1: Measurements of thermal conductivity. (a) Illustration of the experimental set-up. Two silicon microheaters support a van der Waals heterostructure. One of the microheaters is heated by the Joule effect. The heat flux and temperature map are extracted by confocal Raman spectroscopy at 532 nm. (b) Optical image of sample HS1. Dotted lines serve as a guide for the eye to identify the location of the $WSe_2$ and hBN material (scale bar: 10 µm). (c) Equivalent simplified thermal circuit, showing temperature probes $T_{cold}$ and $T_{hot}$, heat source, thermal bath and two thermal impedances ($Z_{2D}$ and $Z_{ref}$). (d) Raman spectrum of the Si microheater under different bias voltages ($V$=0 V to 6 V) at room temperature. (e) Diagram of the position of the Raman peak $E_{2g}$ of $WSe_2$ as a function of the position for the Raman peak $E_{2g}$ of hBN along a sample under Joule heating. The two black vectors define two new axes, governed either by pure deformation or by pure heating.

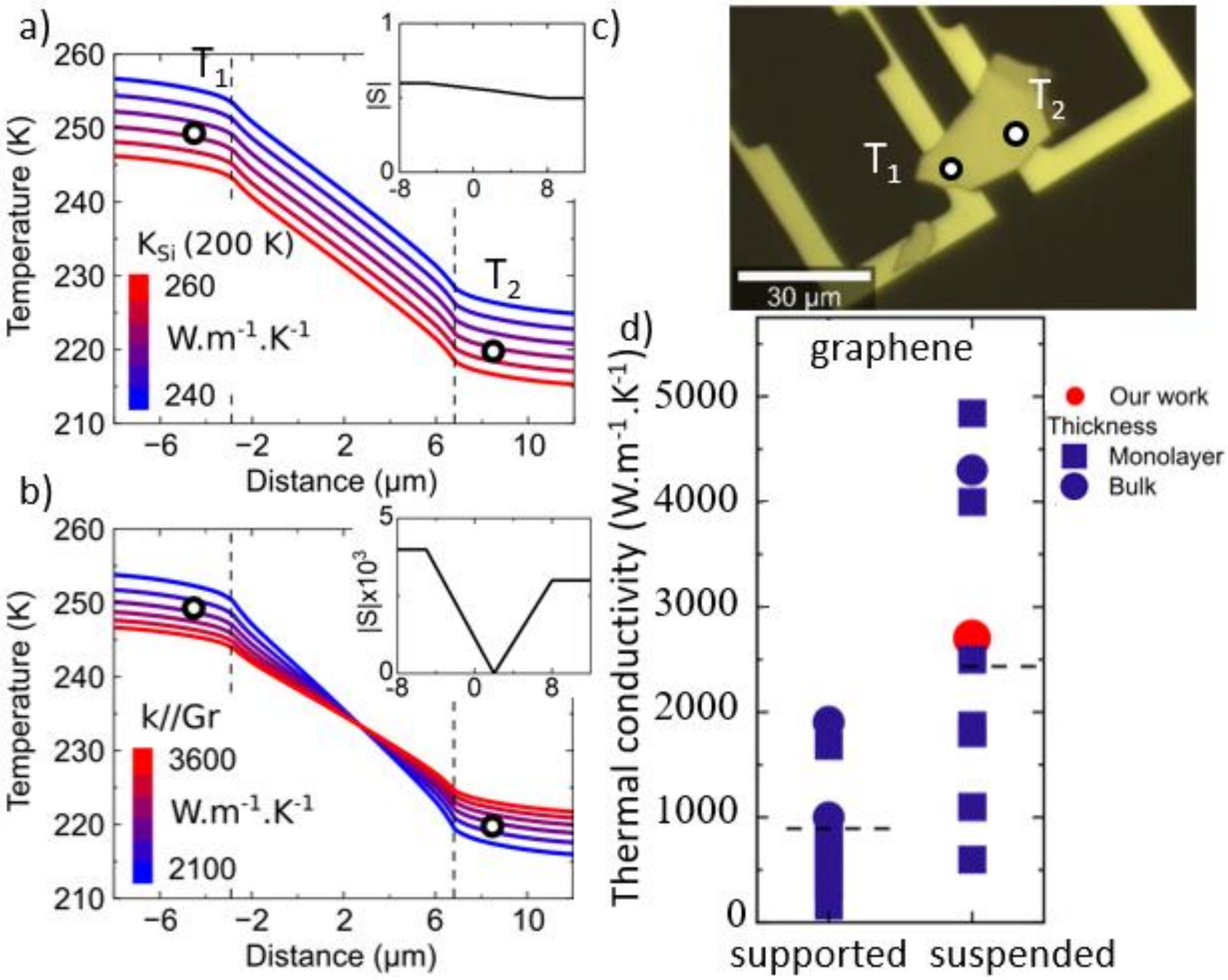

Figure 2: Thermal conductivity of suspended graphite, sample Gr1. a) and b) Calculated temperature profiles along a graphite flake for different thermal conductivities of Si and graphite, respectively. Lines are simulation, dots are measured data a) with $k_{2D} = 2700\mathrm{W.m^{-1}K^{-1}}$ and b) by fixing $k_{Si}(200\mathrm{K}) = 252\mathrm{W.m^{-1}K^{-1}}$ and varying $k_{2D}$. The dashed lines delimit the supported (edge areas) and the suspended part (middle area). The dots represent the measured temperature of our sample. In inset the sensitivity $S$ as $S = \partial T/\partial k$. c) Optical image of the sample d) Comparison of thermal conductivity measured in different configurations for graphene extracted for the literature. The red points are relative to our work. The horizontal dashed line is the mean value for each column.

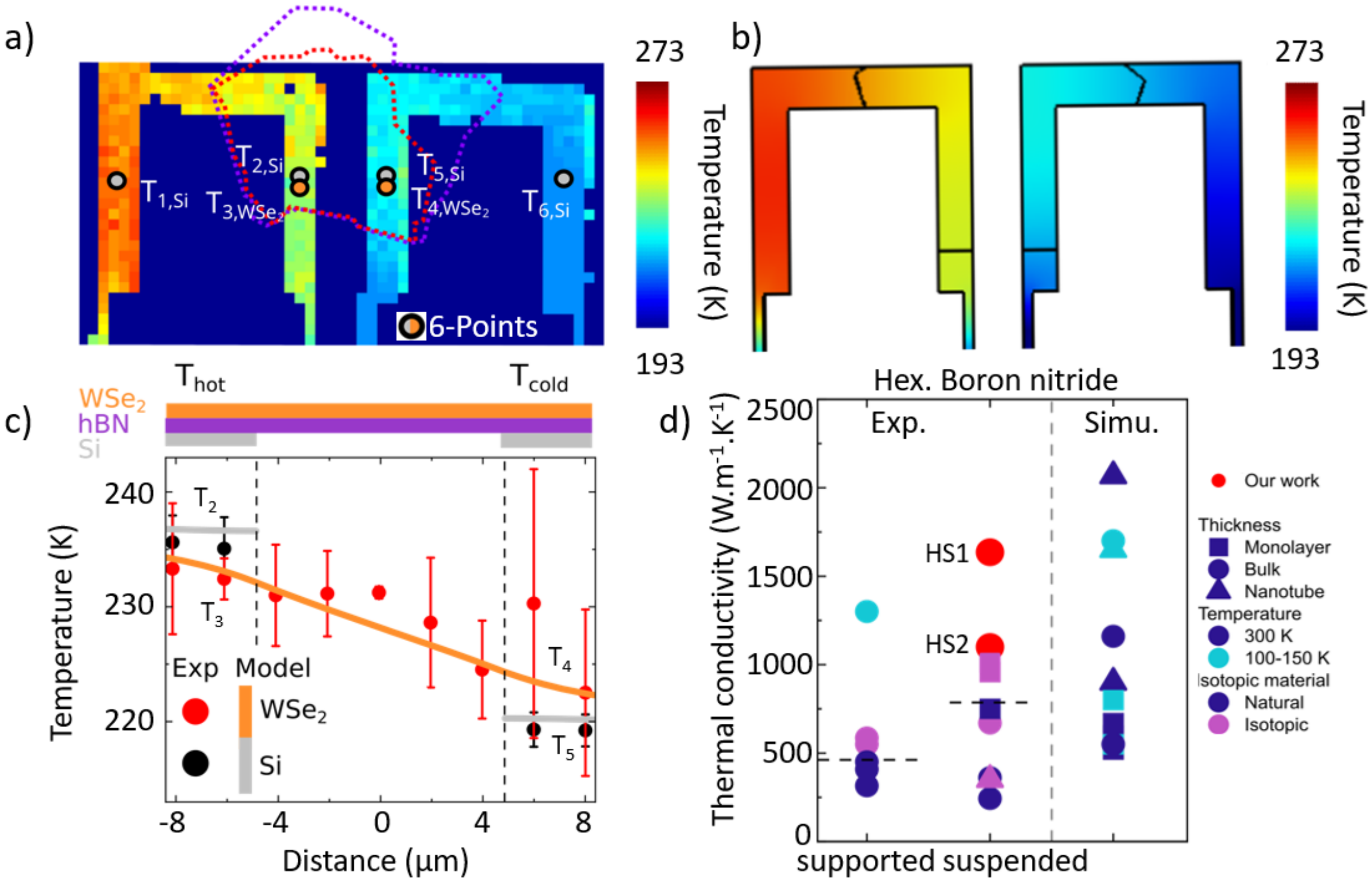

Figure 3: Temperature cartography of the vdW-HS shown in Figure 1b (HS1). a) and b) Experimental and simulated temperature mapping of the two cantilevers, respectively. for $T_{bath} = 109\text{K}$ and $P = 4.6\text{mW}$ . c) Temperature profile, experimental (point) and simulated (line) for $WSe_2$ and silicon along the vdW-HS made of hBN and $WSe_2$. d) Comparison of thermal conductivity measured in different configurations for hBN, extracted from the literature. The horizontal dash line is the mean value for each column.

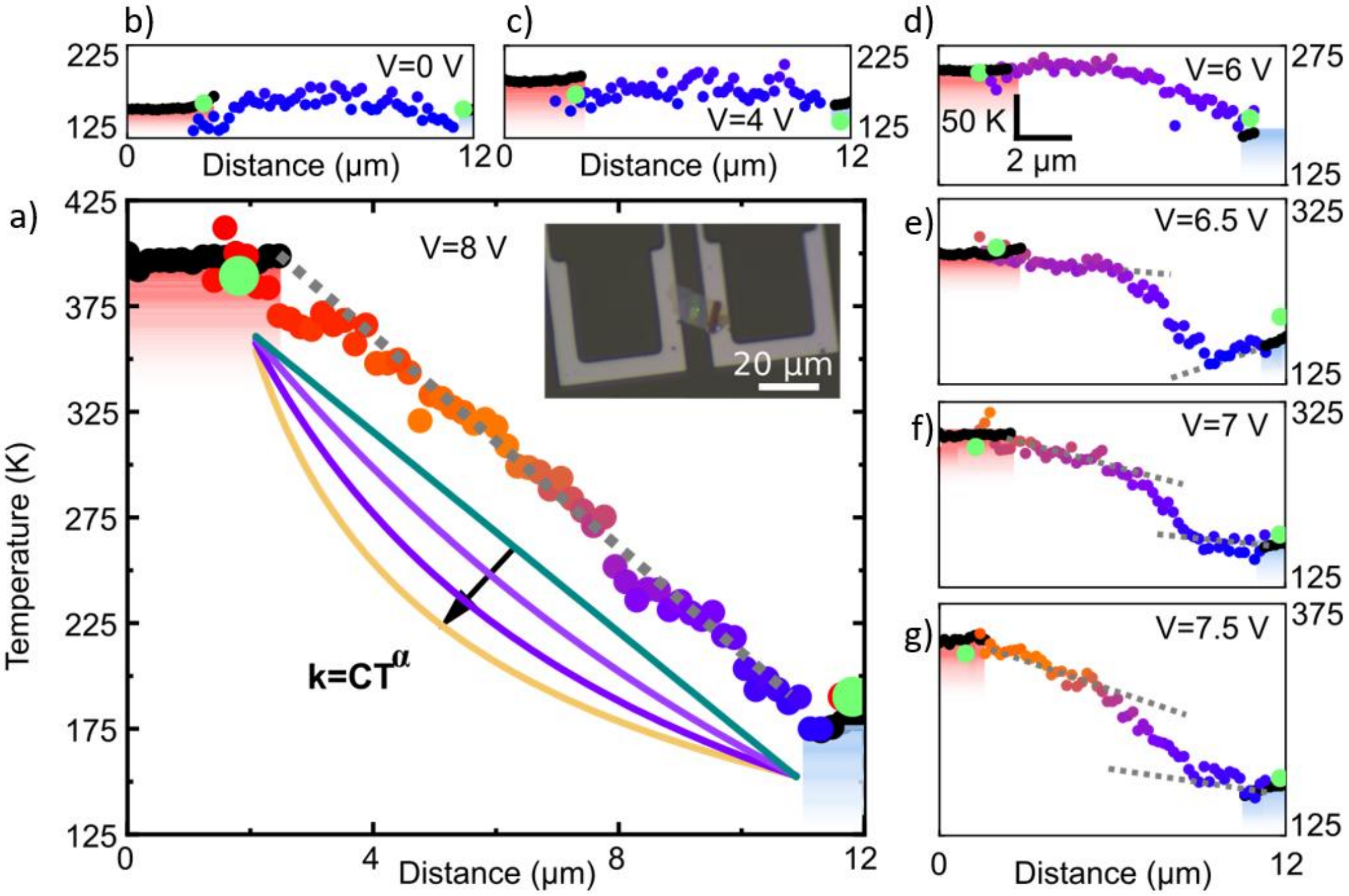

Figure 4: Temperature profile from linear to non-linear for sample HS2. a) to g) Temperature of silicon (black) and $WSe_2$ (colored point) along the 2D sample for $V$= 8, 7.5, 7, 6.5, 6, 4 and 0 V. The green dots are the average temperature of $WSe_2$ in the supported region. Grey dashed lines serve as a guide for the eyes. In a), the four colored lines represent the temperature profile expected in the classical diffusion model for different coefficients $\alpha$ = {0, -1, -2, -3} as $k_{2D}(T) = CT^{\alpha}$. The inset shows the optical image of the sample LMM2.

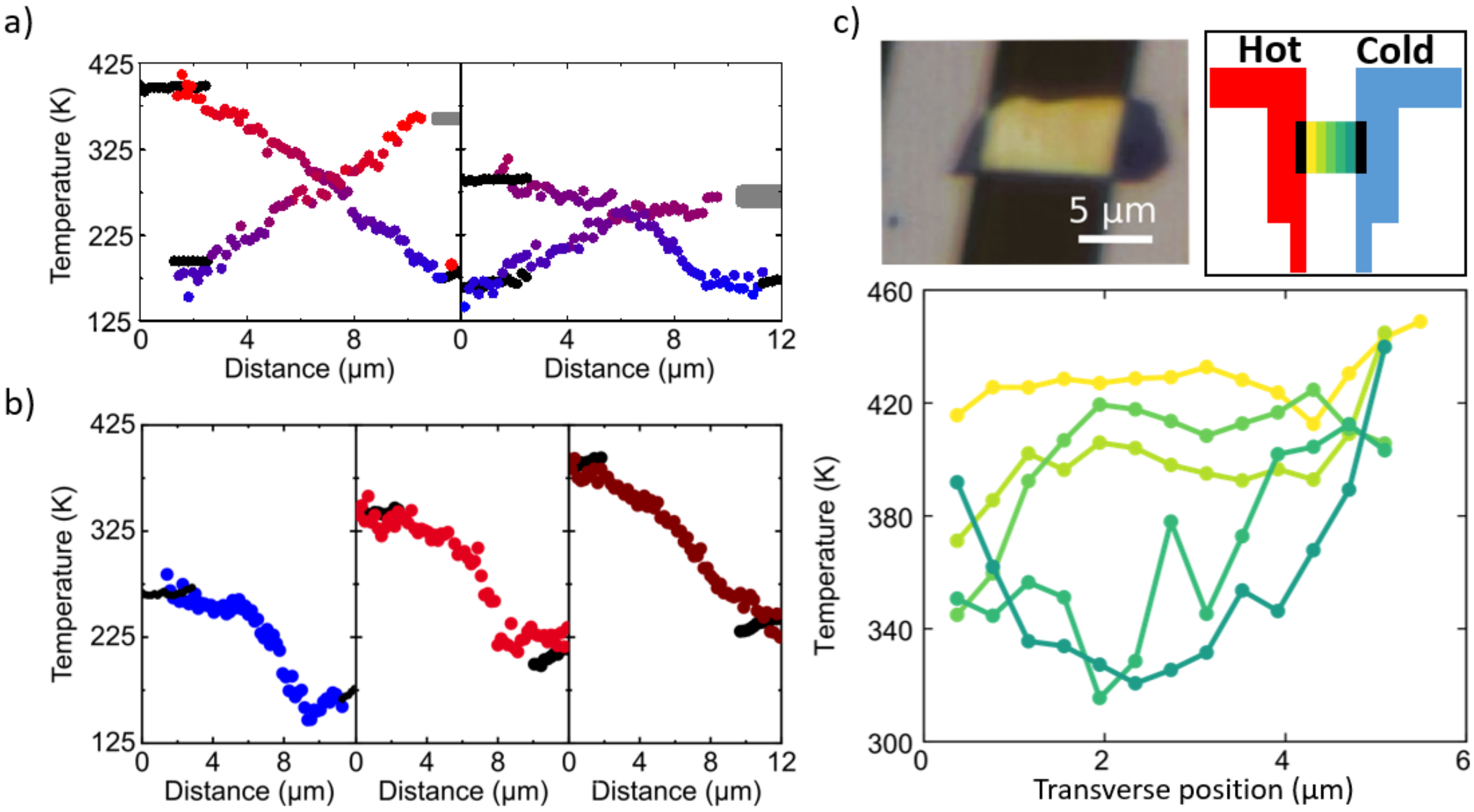

Figure 5: Nonlinear transport. a) Longitudinal temperature profile, along the x-axis, when the direction of heat flow is reversed with respect to the measurement in Fig. 4a, when thermal transport in HS2 shows a linear (left) and nonlinear (right) behavior. b) Longitudinal temperature profile along the *x*-axis for different $T_{bath} = 157.15\text{K}$, $165.15\text{K}$ and $186.15\text{K}$ but the same $\Delta T_{2D}$ for HS2. c) Optical image of HS3, illustration of the measurement and temperature along the transverse direction for HS3 with the optical image of the sample.

# Extreme Longitudinal Thermal Conductivity and Non-Diffusive Heat Transport in Isotopic hBN

Cléophanie Brochard-Richard[1], Gaia Di Berardino[1], Etienne Herth[1], Chen Wei [1], Federico Panciera [1], Thomas Poirier[2], James H. Edgar [2,], , Bernard Gil [3], Guillaume Cassabois [3], Maria Luisa Della Rocca[4], Suman Sarkar [5], Nedjma Bendiab [5], Laëtitia Marty [5], Fabrice Oehler [1], Abdelkarim Ouerghi [1], Julien Chaste [1*]

[1]Université Paris-Saclay, CNRS, Centre de Nanosciences et de Nanotechnologies, 91120, Palaiseau, France.
2 Tim Taylor Department of Chemical Engineering, Kansas State University, Durland Hall, Manhattan, KS 66506-5102, USA
3 Laboratoire Charles Coulomb (L2C), UMR 5221 CNRS-Université de Montpellier, F-34095 Montpellier, France
4 Université Paris Cité, CNRS, Laboratoire Matériaux et Phénomènes Quantiques, F-75013, Paris, France
5 Université Grenoble Alpes, CNRS, Grenoble INP, Institut NEEL, F-38000, Grenoble, France.
* Corresponding author: julien.chaste@universite-paris-saclay.fr

# Supplementary notes

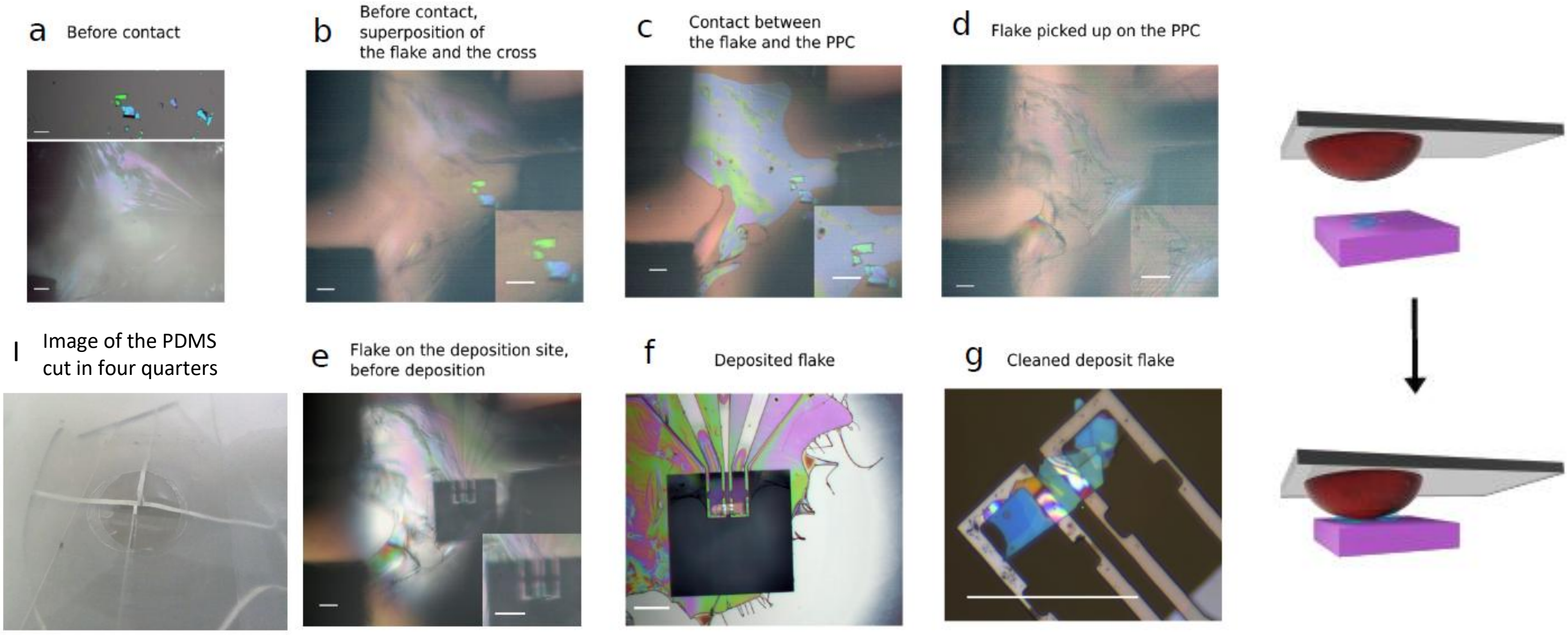

# 1. Soft transfer method

**Figure S1-1: The different steps of the soft dry transfer process** developed to transfer the 2D material on top of the microheater without any strain. Scale bar=50 µm. 3D image are done with Blender.

The transfers were performed using a commercial transfer station from HQ Graphene. For the exfoliated hBN, the flake was transferred using the pick-up technique [1,2], consisting of PPC-coated PDMS hemispheres, to catch the flakes. The use of water is known to enhance transfer efficiency due to capillary forces between water and two-dimensional materials [3,4], and has already been employed by authors[5–7]. This technique was employed for the transfer of $WSe_2$ grown by chemical vapour deposition (CVD). To collect the $WSe_2$ flakes, a volume of 3 μL of demineralized water, with a droplet diameter of about 400 μm was deposited to the surface. The PPC/PDMS structure is then brought into contact with the flakes. The temperature is bring to 308.15 K in order to optimize the contact. The flakes are then removed from the surface during the pick-up step at 300K.

Applying the 2D material onto the silicon cantilevers is a delicate process. In contrast to the typical fabrication of suspended 2D materials, it is essential to consider the pressure exerted by the PDMS hemisphere on the suspended silicon cantilevers and the reduced contact area, which is approximately 30 $μm^2$. To this end, a transfer method was developed whereby only a thin film of suspended PPC covered by the 2D material comes into contacts with the cantilevers. To enhance adhesion and reduce the native oxide before transfer, the substrate was subjected to plasma treatments based on $O_2$ and $SF_6$. To create the suspended PPC film, a hemisphere of PDMS is cut in four quarters, with a distance of a few hundred micrometers between each quarter. PPC is then deposited on a silicon substrate, which is subsequently removed with adhesive tape. The tape is perforated to create a suspended film of PPC, which is deposited on top of the previous PDMS structure. This process resulted in the structure shown in Figure S1-1.

During the pick-up step of the hBN flakes with these PPC structure, the temperature rises to 55 °C in order to improve adhesion. The second phase of the transfer process entails the meticulous placement of the flake onto the suspended cantilevers. To prevent excessive stress during this process, it is important to proceed slowly, with a duration of about two hours. Once a small contact between the cantilevers and the PPC is established, the temperature is gradually increased to 65°C. At this temperature, the PPC gradually softens and slowly contacts the surface. The temperature is then gradually elevated to 95°C to facilitate the gradual melting of the PPC. This process prevents any deformation. The PPC is then subjected to evaporation by placing the sample in an oven at 350°C for four hours under vacuum. With this process, the samples are free of contamination.

# 2. Typical samples

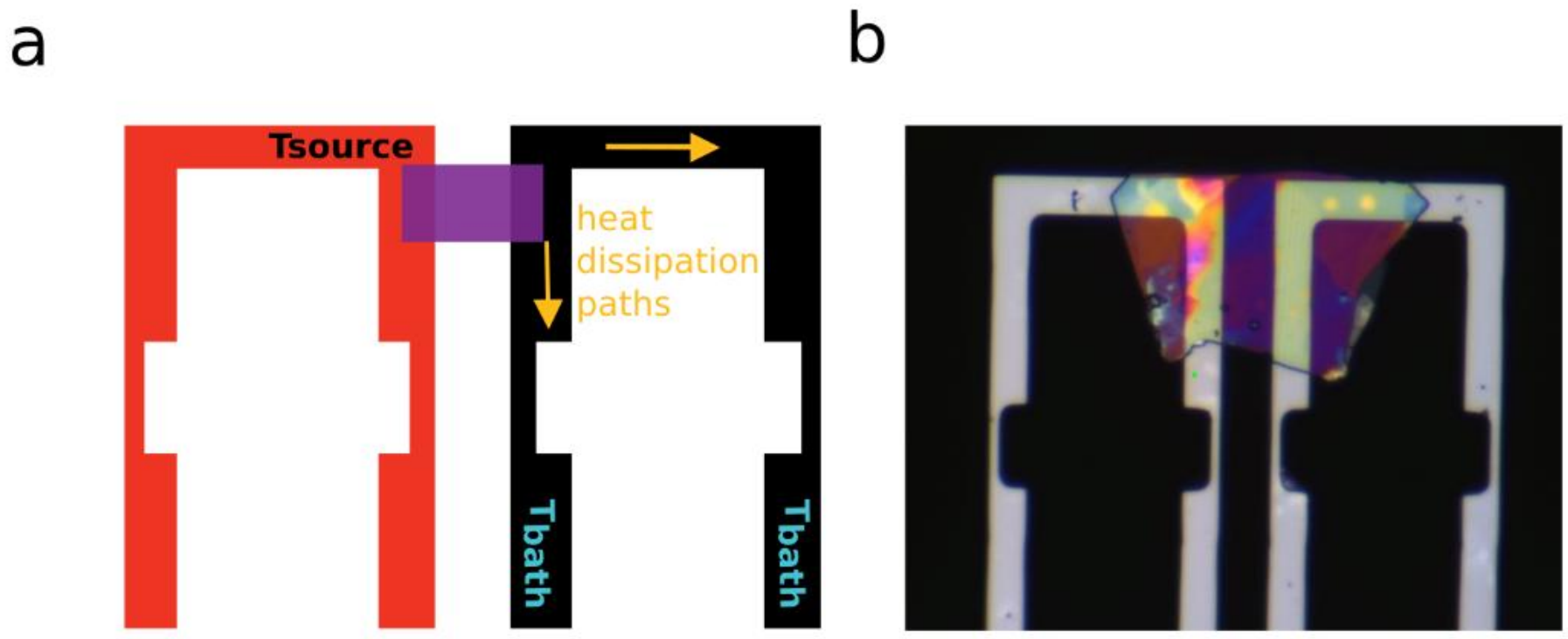

**Figure S2-2: Schematic (a) and optical image (b) of the sample** with a 2D material (purple), suspended between two microheaters in silicon. The red electrode is heat up to $T_{source}$ by Joule heating. The two heat dissipation paths are marked in yellow.

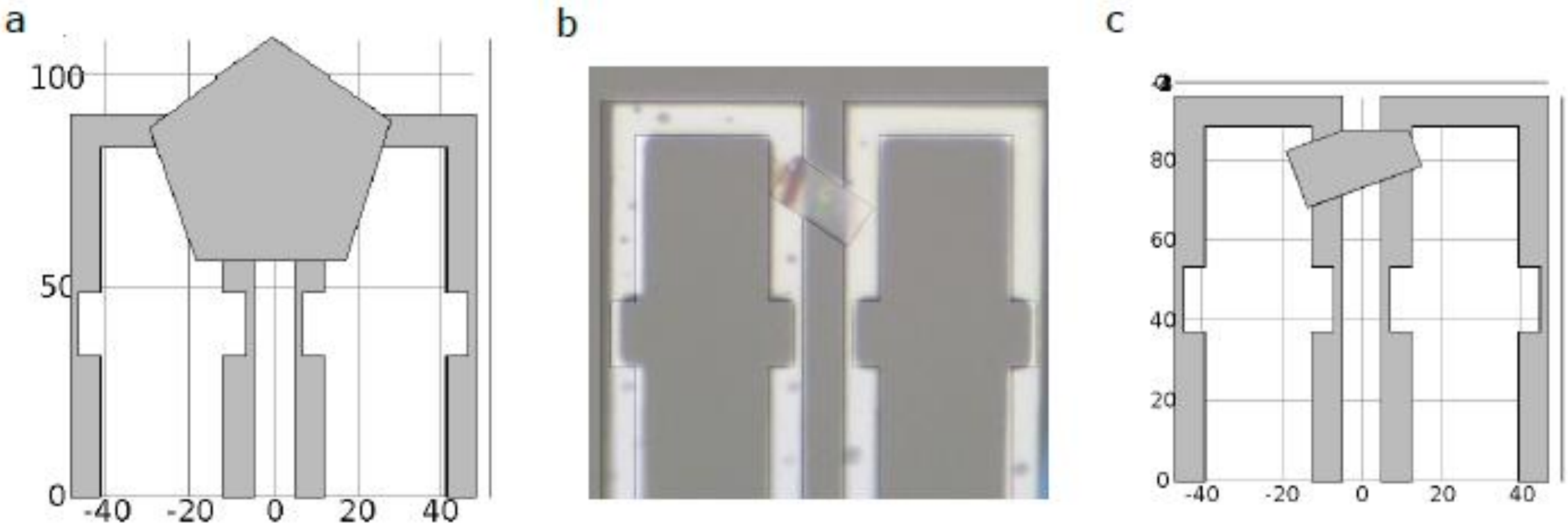

**Figure 2-3: Geometric shapes used in the simulations**. a) Geometry of HS1. b) Geometry of HS2 superposed with an optical image. c) Geometry of Gr1. Scales in micrometers.

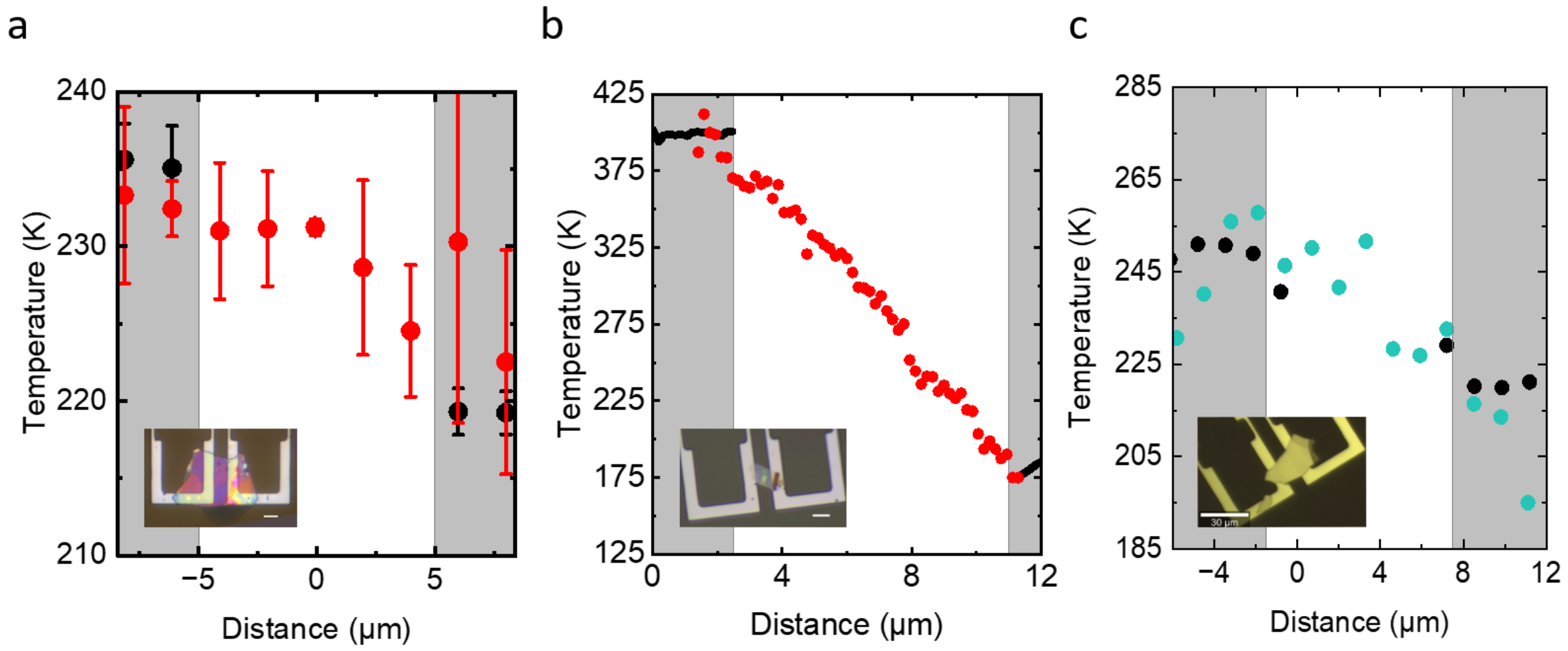

**Figure 2-4: Temperature profiles along the heat propagation direction.** Temperature of silicon (black), $WSe_2$ (red), graphite (blue) in a) HS1 with $P$=4.6 mW, $T_{bath}$=-109 °C. b) HS2 with $P$=6.2mW and $T_{bath}$=-116 °C. c) Gr1 with $P$=5.6 mW and $T_{bath}$=-127 °C. The grey areas correspond to the regions with cantilevers and the white area to the region with the suspended 2D material region. In insets are presented the optical images of the different samples.

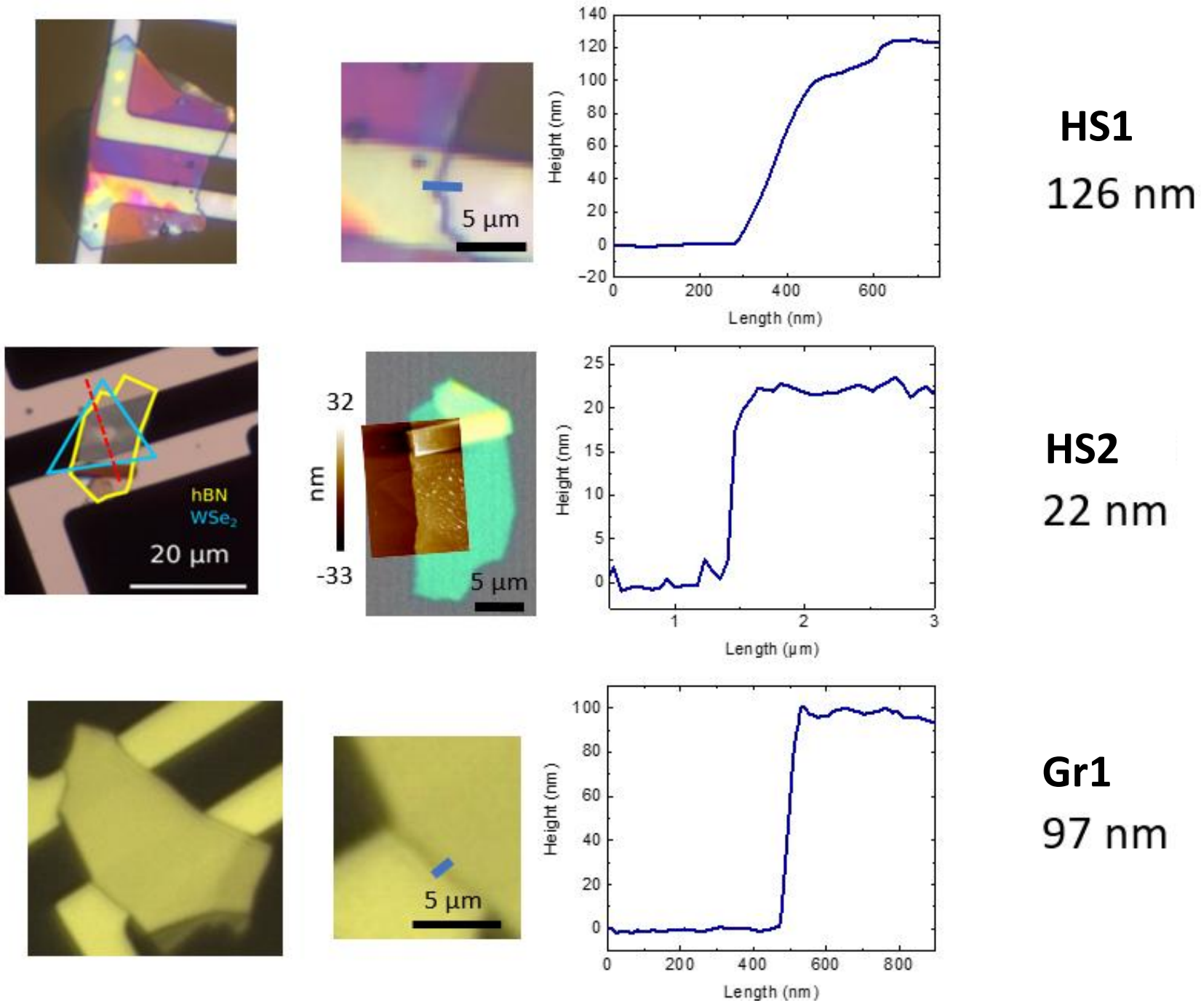

**Figure S2-5: Atomic force microscopy of the different flakes.** For Gr1 and HS1, the thicknesses were measured directly on the suspended membranes.

The electrical conductivity of silicon was determined by the geometry and the extracted electrical power. The temperature dependence of the electrical conductivity has been integrated. The electrical resistance of graphite was considerable, but to prevent any Joule heating of the graphite itself, the measurement was performed with the electrical contacts of the second microheater in floating mode, which was only thermally anchored to the substrate. It is noteworthy that the temperature difference between the two points on the Si cantilever was identical to the graphite temperature (same $T_{hot}$ and $T_{cold}$). It indicates good thermal contacts and confirms the value of $\Delta T_{2D}$.

# 3. Raman spectrum and temperature calibration

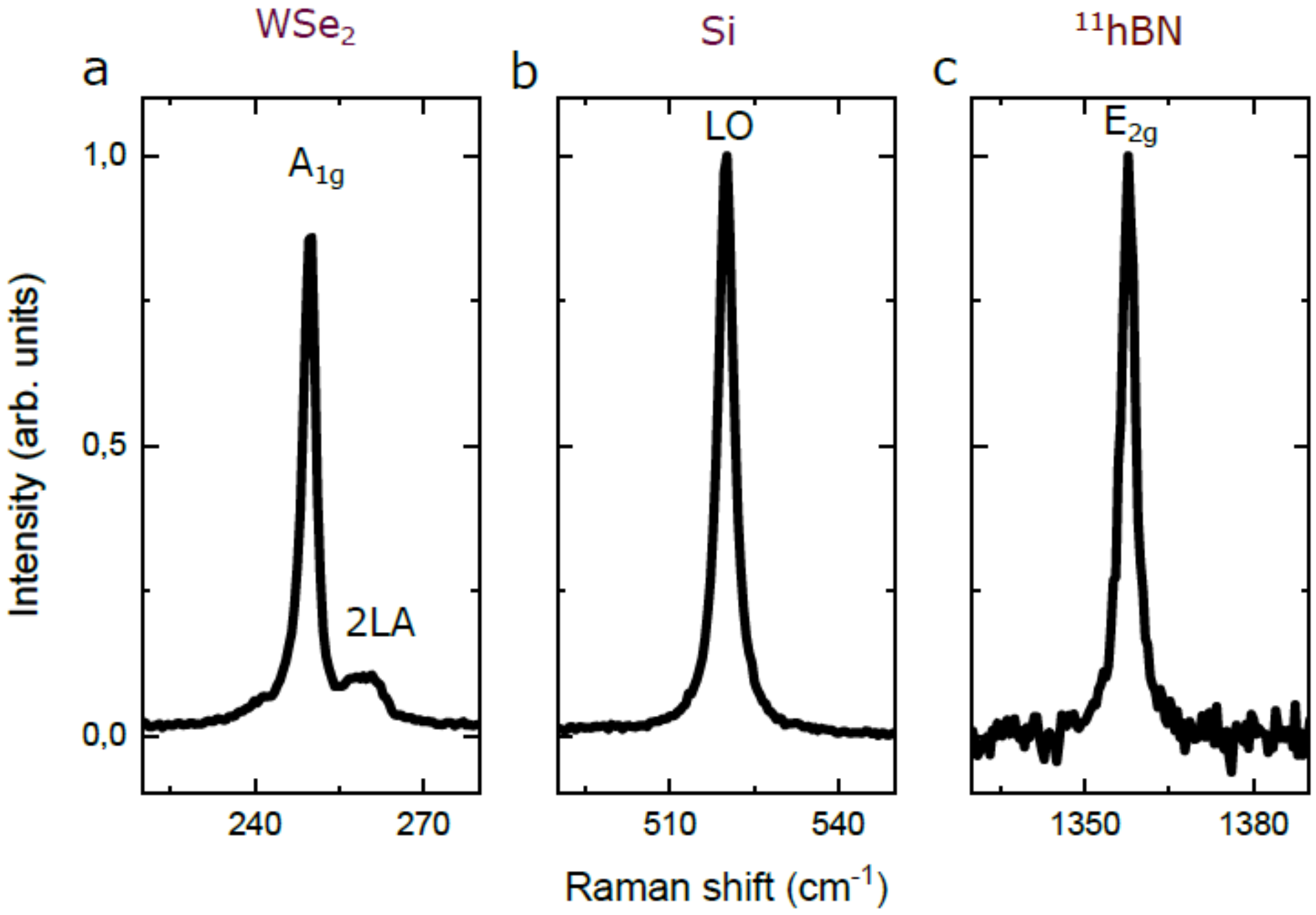

**Figure S3-6: Stokes-Raman spectrum** of a) $WSe_2$, b) silicon and c) $hBN^{11}$ at ambient temperature.

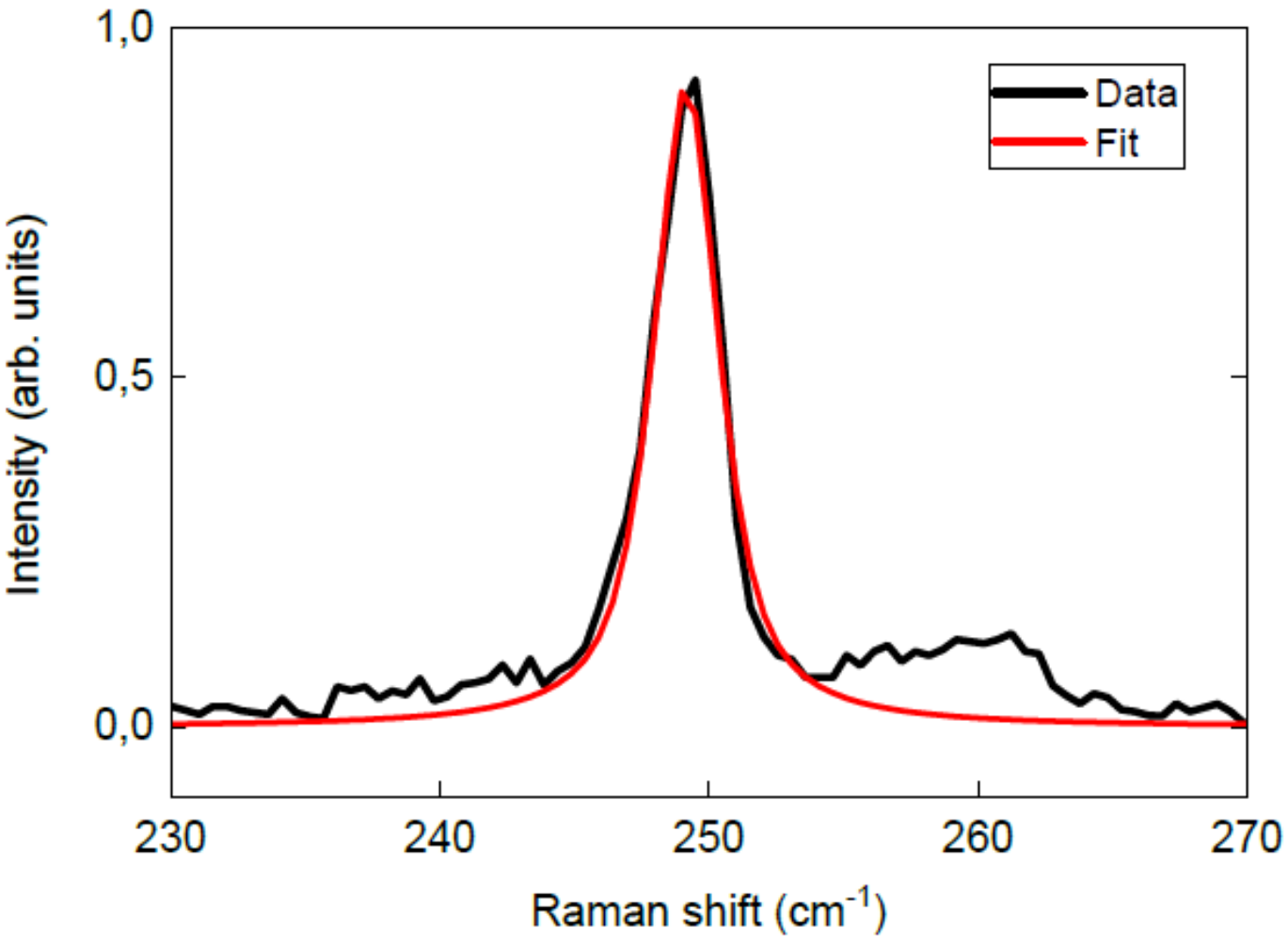

**Figure S3-7: Raman spectrum of $WSe_2$** with fitting by a Pseudo-Voigt function

**First-order thermal coefficient**

At very low temperatures, the frequency $\omega$ of the characteristics vdW materials Raman peaks is almost constant [8–10], while at higher temperature a linear temperature dependence of $\omega$ is commonly used with $\omega(T) = \omega_0 + \chi T$ [11–14]. We measure the first-order thermal coefficient $\chi$ for different two-dimensional materials, such as TMD $MoS_2$ [11–14] or $WSe_2$ [15] but also for Graphene[16–18] and hBN [18–24] and for silicon [25–29].

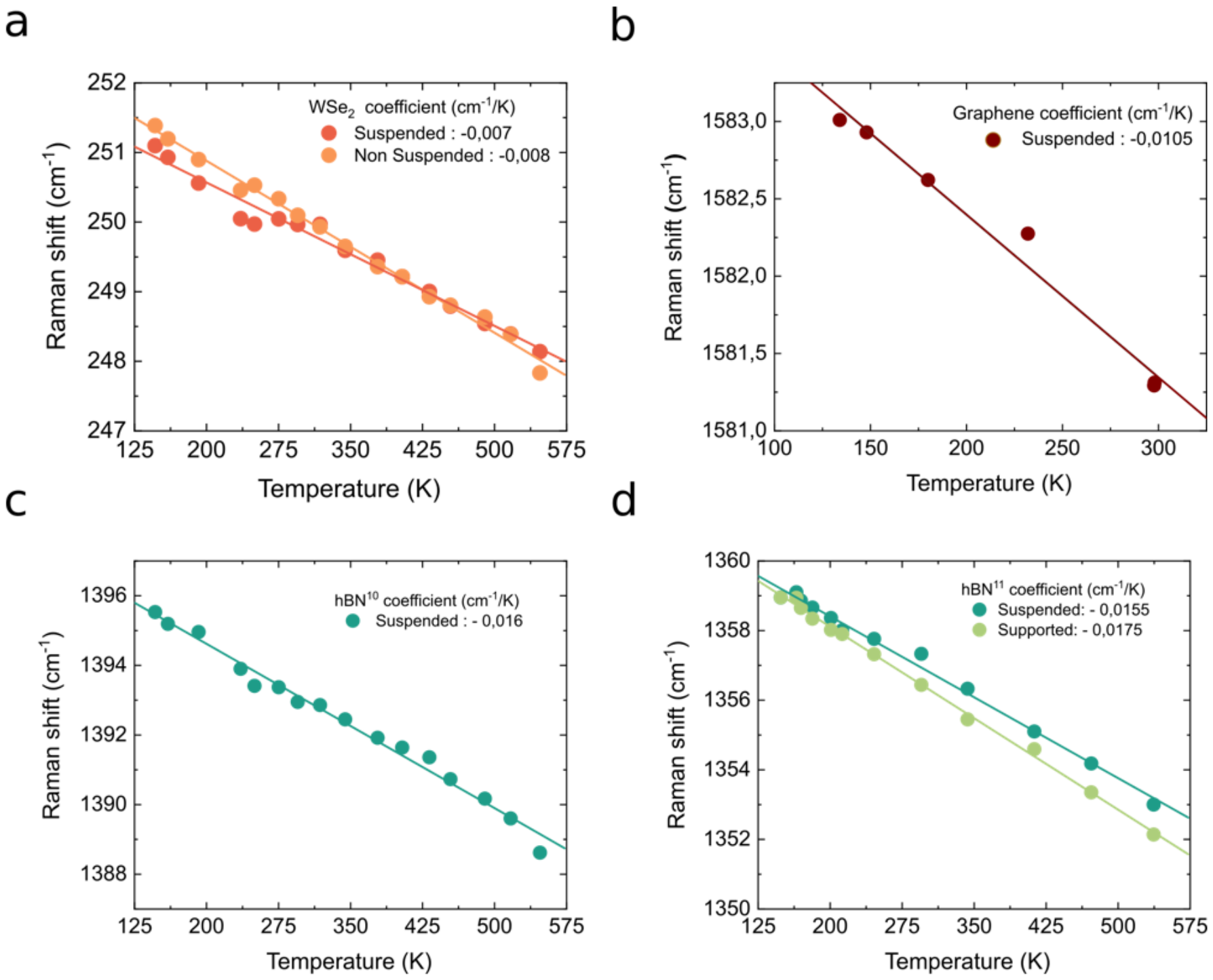

**Figure S3-8: Raman peak position as a function of temperature** for a) the $A_{1g}$ $WSe_2$ peak, b) for the G peak of graphene, c) for the $E_{2g}$ peak of $hBN^{10}$, d) for the $E_{2g}$ peak of $hBN^{11}$.

**Supplementary table 3a : First-order coefficient of Raman spectrum of hBN as extracted from the literature.**

| first-order Raman temperature coefficients χ $E_2$g ( $cm^{-1}.K^{-1}$ ) | Isotropy of h-BN | Layer number | Linear ? | Temperature range (K) | Suspended ? | Ref |
| --- | --- | --- | --- | --- | --- | --- |
| Strain corrected<br>−0.0197 ± 0.0007 | Natural | 11 | Yes | 300-370 | Suspended | [24] |
| Strain corrected<br>− 0.0170 ± 0.0007 | h-BN 10 | 11 | Yes | 300-370 | Suspended | |
| −0.0223 ± 0.0012,<br>−0.0214 ± 0.0010,<br>and −0.0215 ± 0.0007 | Natural | 1<br>2<br>3 | Yes | 300-400 | Suspended | [23] |
| −0.0558 ± 0.0011,<br>−0.0480 ± 0.0022,<br>and − 0.0380 ± 0.0011 | Natural | 1<br>2<br>3 | Yes | 300-400 | On substrate | |
| −0.0191 ± 0.0005 | Natural | Bulk | Yes | 300-400 | Suspended | |
| –0.0341 ± 0.0012,<br>−0.0315 ± 0.0014,<br>and –0.0378 ± 0.0016 | Natural | 1<br>2<br>9 | Yes | 300-450 | On substrate | [22] |
| -0.025 | hBN 10, Natural, hBN 11 | Single crystal | No | 100-600 | On substrate | [24] |
| −0.023 | Natural | Bulk | Yes | 300-680 | On substrate | [20] |
| − 0.04123<br><br>− 0.02385 | Natural | 16.2 nm<br><br>36.2 nm | Second order poly.<br>-8.446 × 10−5<br>− 2.501 × 10−5<br>cm−1 $°C^2$ | 80-473 | On substrate | [18] |
| -0.025 | Natural | Bulk | With DFT | 80-600 | On substrate | [21] |

**Supplementary table 3b : First-order coefficient of Raman spectrum of Si as extracted from literature.**

| First-order Raman temperature coefficients χ $E_2$g ( $cm^{-1}.K^{-1}$ ) | Linear ? | | Temperature range (K) | Article |
| --- | --- | --- | --- | --- |
| -0.054 | Yes | | 300-1200 | [25] |
| -0.0216 | No | | 10-800 | [26] |
| From- 0.02 to -0.034 depending of the reference | Yes | | 240-400 | [27] |
| −0.022 | Yes | | 300-420 | [28] |
| -0.047 | Yes | | 180-800 | [29] |

**Stokes and anti-Stokes calibration.**

The temperature can be also determined by measuring the ratio between the intensity of the Stokes and anti-Stokes peaks. The probability of Stokes or anti-Stokes scattering depends on the density of active Raman phonons. The ratio between the two peaks dependents on the temperature [30–34]:

$$\frac{I_{AS}}{I_S} = \frac{(\nu_{laser} + \nu_{RS})^n}{(\nu_{laser} - \nu_{RS})^n} e^{\frac{-hc.\nu_{RS}}{k_B T}}$$

The temperature can therefore be writted as:

$$T = \frac{-hc.\nu_{RS}}{k_B T} . \frac{1}{n\left(ln(\nu_{laser} + \nu_{RS}) - ln(\nu_{laser} - \nu_{RS}) + ln(I_S/I_{AS})\right)}$$

With $I_{AS}$ the intensity of the (Anti-)Stokes Raman peak, $\nu_{laser}$ the frequency of the laser, $\nu_{RS}$ the frequency of the Raman peak and n a coefficient. In the literature, $n$=4 [30–33,35,36], $n$=3 [30,31,34,36,37] or even $n$=0 [36] have been reported. It is explained that under thermal equilibrium, n is dependent on the detection process [24,30,31].

Figure S3-9a shows the variation of the LO silicon Raman peak as a function of temperature. Figure S3-9 b illustrates the variation of the position of this silicon peak as a function of the temperature of the Linkam cell. Subsequently, a coefficient $\chi$= -0.0187 $cm^{-1}$. $K^{-1}$ is determined by linear extrapolation, based on the assumption that $\omega(T) = \omega_0 + \chi T$. In addition, the temperatures evaluated with the Stokes/Anti-Stokes intensity ratio according to the aforementioned formula with $n$= 4, 3 and 0 are plotted in red, orange and yellow, respectively. We note that there is a discrepancy of about 10 °C between the temperature of the Linkam cell and the Stokes/Anti-Stokes intensity ratio. As a consequence, we decide that the temperature of the Linkam cell should serve as an absolute reference between -200°C and 20°C. To compensate for this offset, a correction factor of 0.91, 0.89 and 0.83 was inserted into the previous formula for n = 4, 3 and 0 respectively. We note that the solutions for n=0 did not converge to the desired results. Calibration using the Stokes-Anti- Stokes measurement enables the calibration curve to be extended to temperatures higher than 20°C at the microheater, which is not possible with the Linkam cell temperature alone.

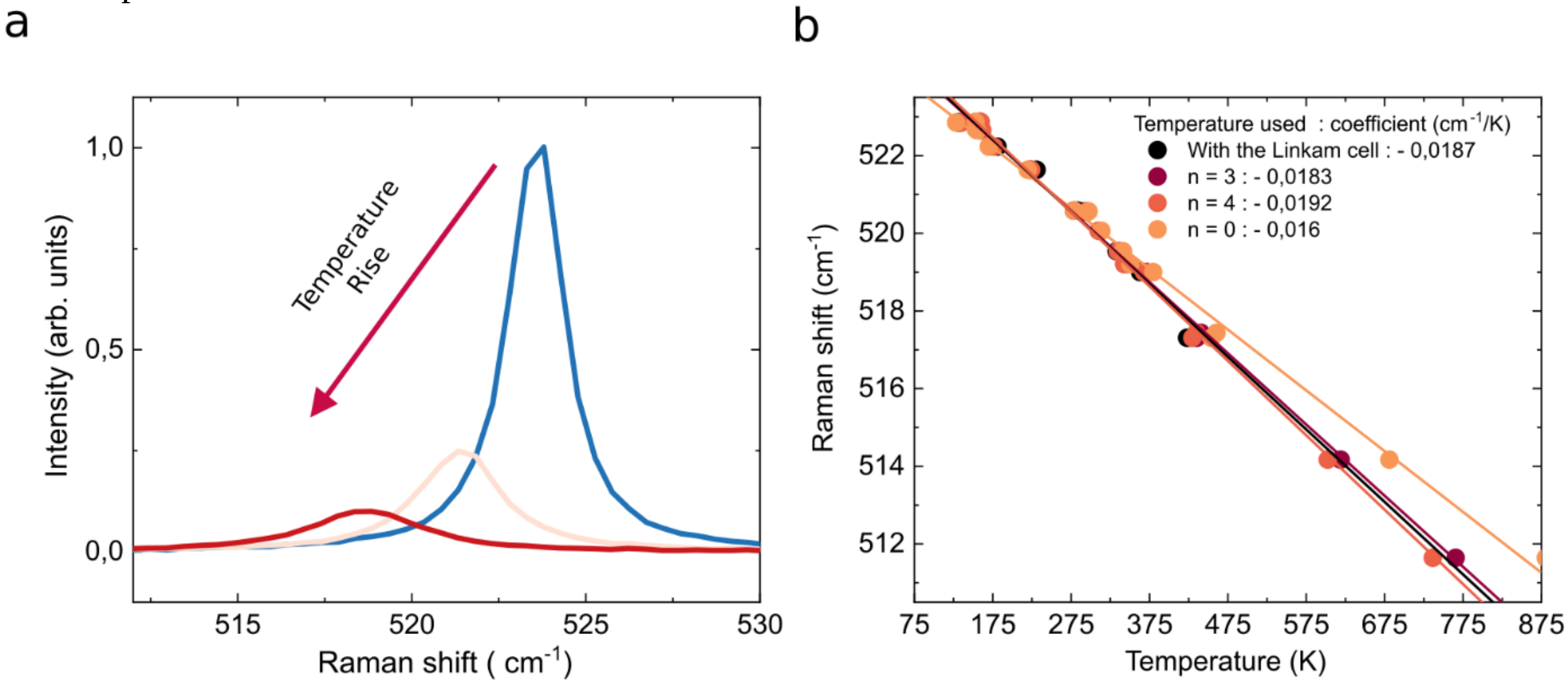

**Figure S3-9: Temperature dependence of the Raman peak of silicon.** a) Stokes Raman spectrum at three temperatures with the same laser power. b) Position of the Raman peak as a function of temperature with the different linear extrapolations.

# 4. Joule heating, laser heating and $WSe_2$ thermometry

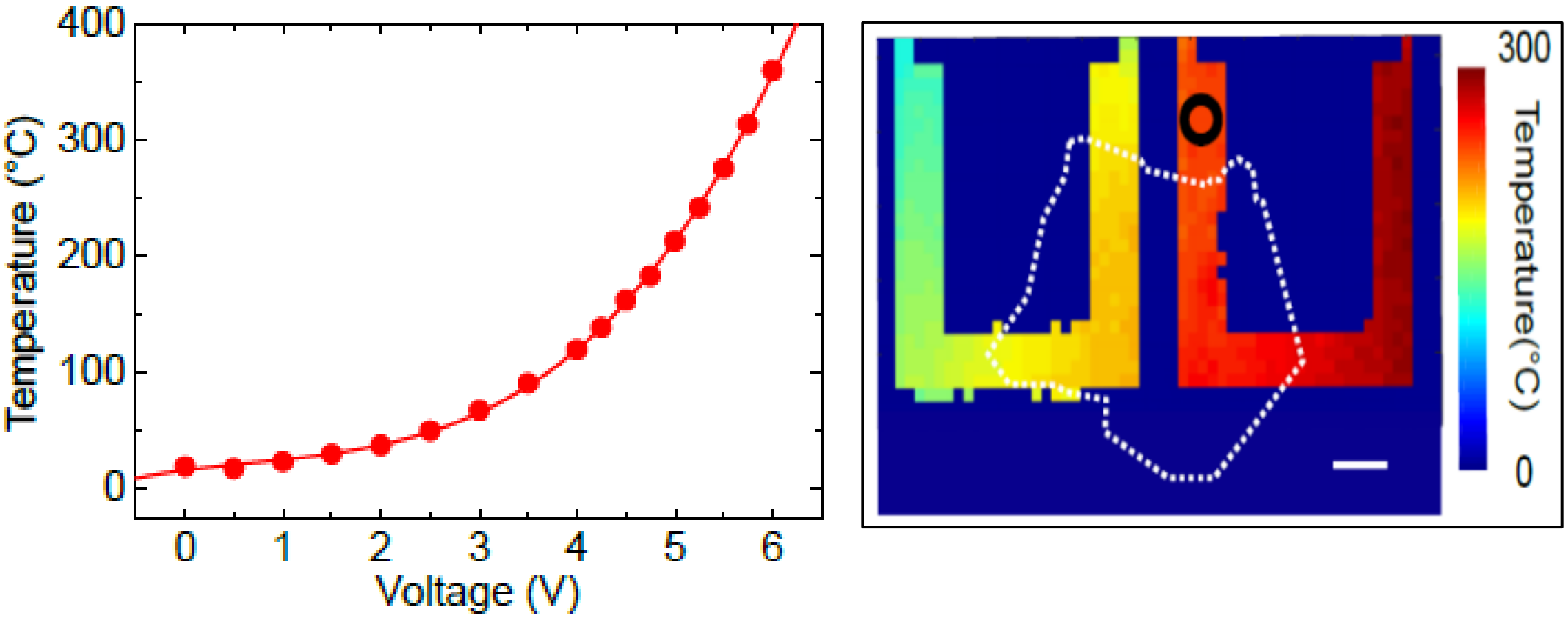

**Figure S4-10: Joule heating in a silicon cantilever**: a) Temperature of the silicon cantilever as a function of the applied voltage. b) Temperature map along the two cantilevers for HS1, extracted from the Si peak. The measurement was performed at $T_{bath}$ =23°C.

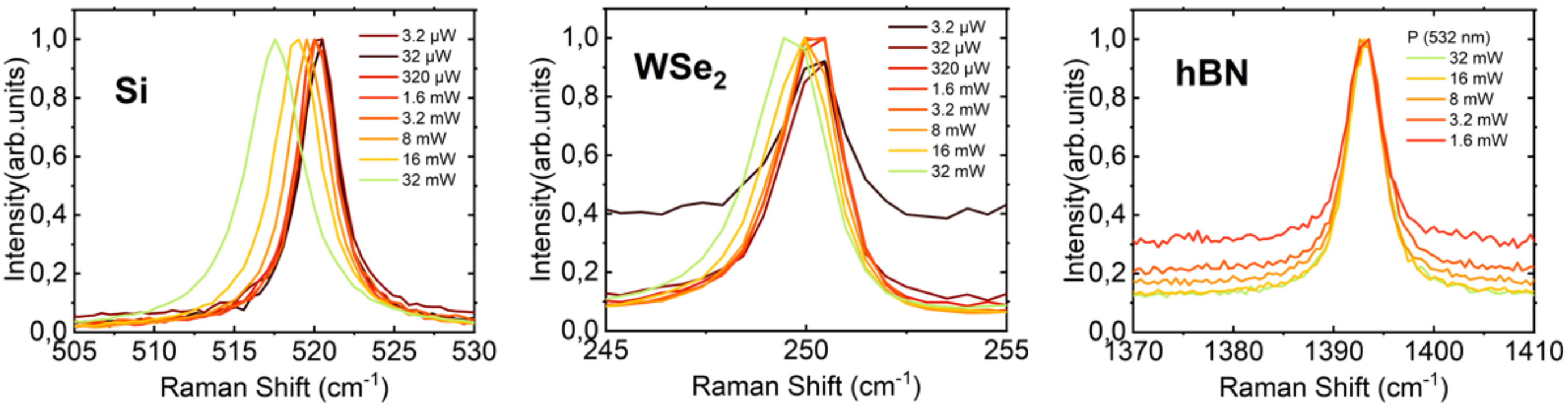

**Figure S4-11: Raman signature of a suspended heterostructure with $WSe_2$ on top of hBN as a function of the applied optical power.** (right) Raman signature of Si microheater as a function of the applied optical power. (middle) Raman signature of $WSe_2$ on top of the hBN as a function of the applied optical power P. (left) Raman signature of the hBN as a function of the applied optical power.
We do not observe a laser heating of hBN up to 3.6 mW.

a

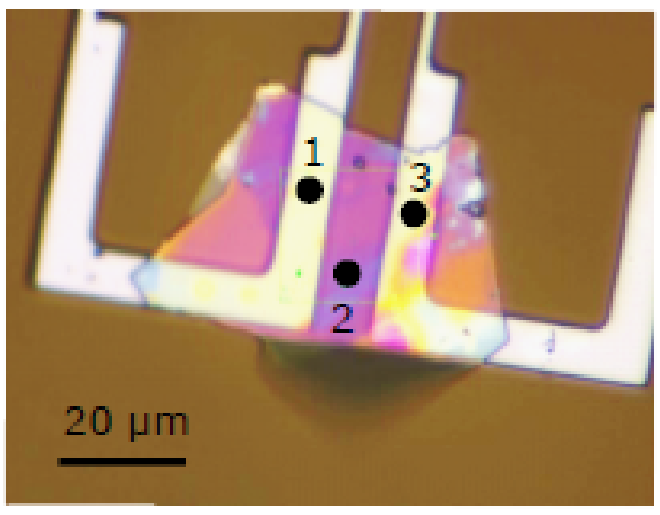

b

| Points | hBN at 0 V (°C) | $WSe_2$ at 0 V (°C) | Si at 0 V (°C) | hBN at 6 V (°C) | $WSe_2$ at 6 V (°C) | Si at 6 V (°C) |
| --- | --- | --- | --- | --- | --- | --- |
| 1 | - 104.7 | - 104.8 | - 120.7 | - 37.5 | - 41.5 | - 51.9 |
| 2 | - 82.3 | - 93.6 | / | - 41.1 | - 40.9 | / |
| 3 | - 94.7 | - 94.0 | - 120.8 | - 50.1 | - 44.1 | - 70.2 |

**Figure S4-12 : Temperature measurements at different points in HS1.** a) Optical image of the sample HS1 with the three measurements positions in black. b) Table with the temperatures of the different materials at three positions and for $V$=0 V and $V$=6 V.

# 5. Absence of deformation and optical separation of strain from Raman measurements

Given the sensitivity of Raman spectroscopy to deformations, it is crucial to determine with precision whether mechanical deformations and forces are exerted on the cantilevers or on the 2D material. To achieve this, a variety of techniques were employed. The first step was to determine whether any optically discernible deformations occurred during the heating process, such as defocusing of the structure or the emergence of visible folds. The second approach involved using atomic force microscopy to assess the surface of the 2D material during the heating of the structure. This allows to verify the absence of any folds or bends at the nanometer scale. The third method is illustrated in Figure 1e and employs direct Raman spectroscopy to identify and separate the mechanical stress component from the temperature component on the Raman spectrum. This method enables to quantify the mechanical stress at 0.1%, which is negligible in the Raman signature of $WSe_2$ and can be separated in the data.

The fourth method refers to the measurements presented in Figure S2-4b. We note here that the temperature points for the silicon and two-dimensional materials are well aligned at the contacts level, indicating the absence of an relative strain. However, an asymmetry of strain between the silicon and the two-dimensional material is expected due to the geometric aspect ratios.

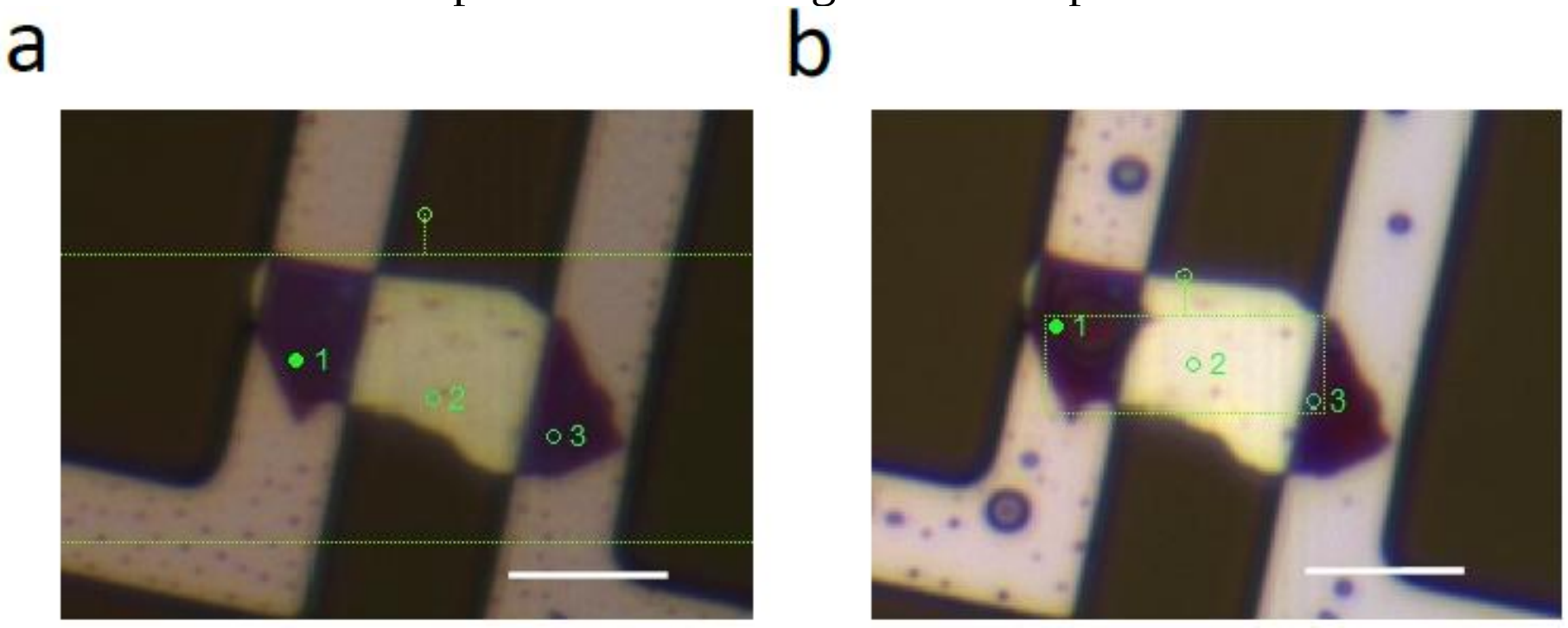

**Figure 5-13: Optical image of the sample.** (a) Without and (b) with electrical heating at $V$=5V at $T_{bath}$=-120 °C. Scale bar=10 µm. We do not see any strong deformation of the sample. This is confirmed for all samples.

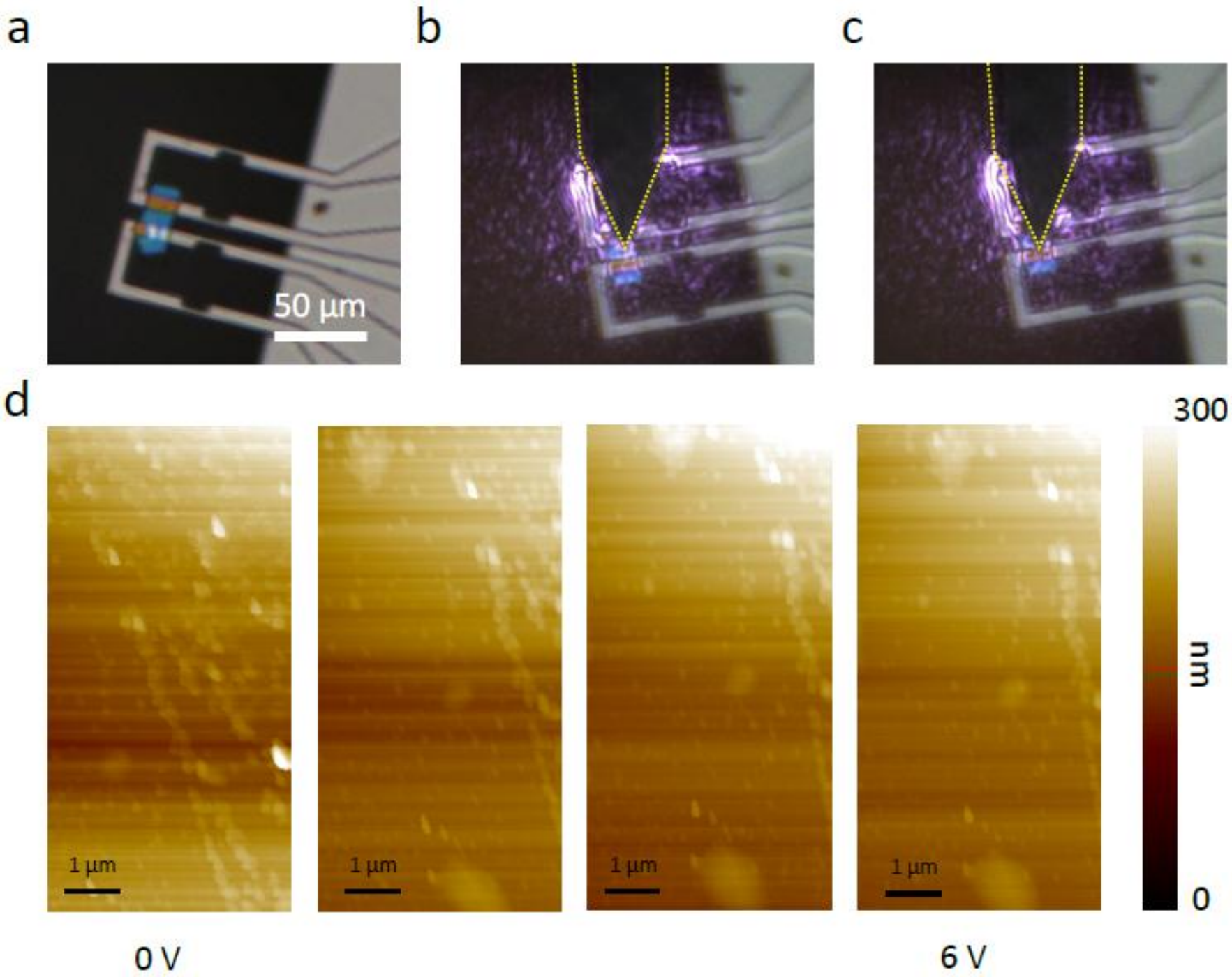

**Figure 5-14: Atomic force microscopy of a suspended flake of hBN**. a) Optical image of the sample, b) and c) Optical images of the sample during the atomic force microscopy measurements. d) topographies of a suspended part of the hBN with $V$ between 0 and 6 V.

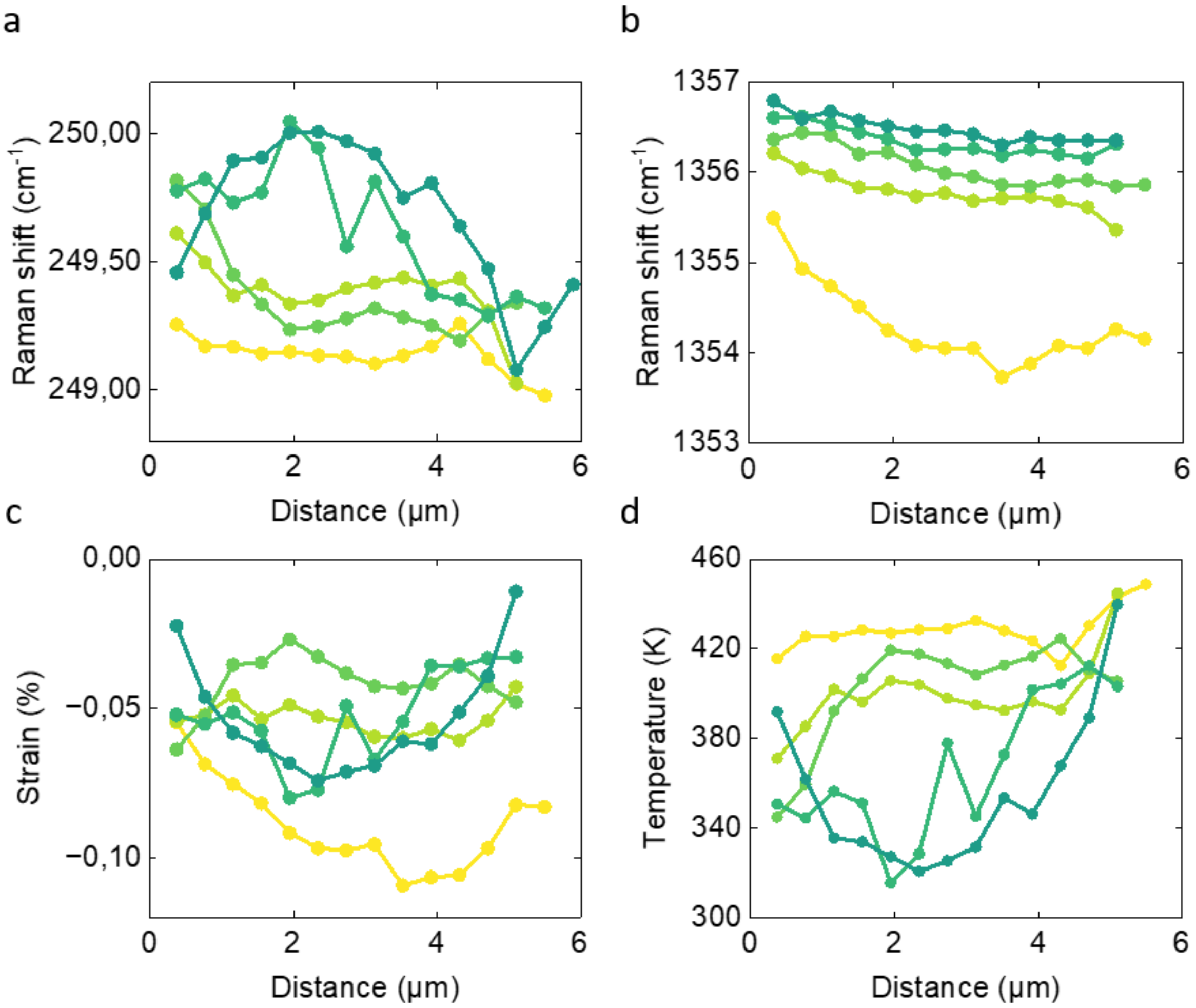

**Figure S5-15: Optical separation of strain and temperature for sample HS3.** a) Position of the $E_{2g}$ peak of hBN at varying x-values (longitudinal direction) along the y-values (transverse direction). b) Position of the $A_{1g}$ peak of $WSe_2$ at varying $x$-values along the $y$-values. c) Extracted values of strain (bidirectional) obtained for 2D heterostructures along the $y$ direction at varying $x$-values. d) Same procedure for temperature.

It is possible to extract information from the Raman shift on both temperature and strain for the heterostructure composed of hBN and $WSe_2$. All data points presented in Figures S5-15 are included in Figure 1e in the main text. The data are aligned with the directions of the strain and temperature axis. They correspond to homogeneous deformations along the heterostructure and homogeneous heating or cooling of the heterostructure. This demonstrates that temperature and strain can be optically separated in our devices and that the $WSe_2$ flake is at the same temperature of the hBN flake. hBN is highly sensitive to strain [38], while the $WSe_2$ peak is mainly sensitive to temperature.

# 6. Temperature uncertainty and parasitic thermal effects

The determination of the temperature standard deviation is detailed here. We determine $\delta T_{Si} = 3°C$ for silicon, $\delta T_{WSe2} = 5°C - 8°C$ for $WSe_2$, and $\delta T_{Gr} = 3.5°C$ for graphene. Figure S6-16 shows the measured temperature for sample HS1 (a) and sample Gr1 (b) when no heating of the microheater is applied. From these measurements we can extract an uncertainty of 5°C for $WSe_2$, since data for each temperature value on the longitudinal *x*-axis is an average over 5 points on the *y*-axis (the standard deviation corresponds to the error bar in Figure 3a). It is confirmed that the temperature of the silicon holder was well defined at $T_{bath}$. This test also demonstrates that there is no parallel channel of thermal conduction between the two cantilevers, in addition to the conduction through the 2D material, neither through residual air conduction nor radiative thermal transport.

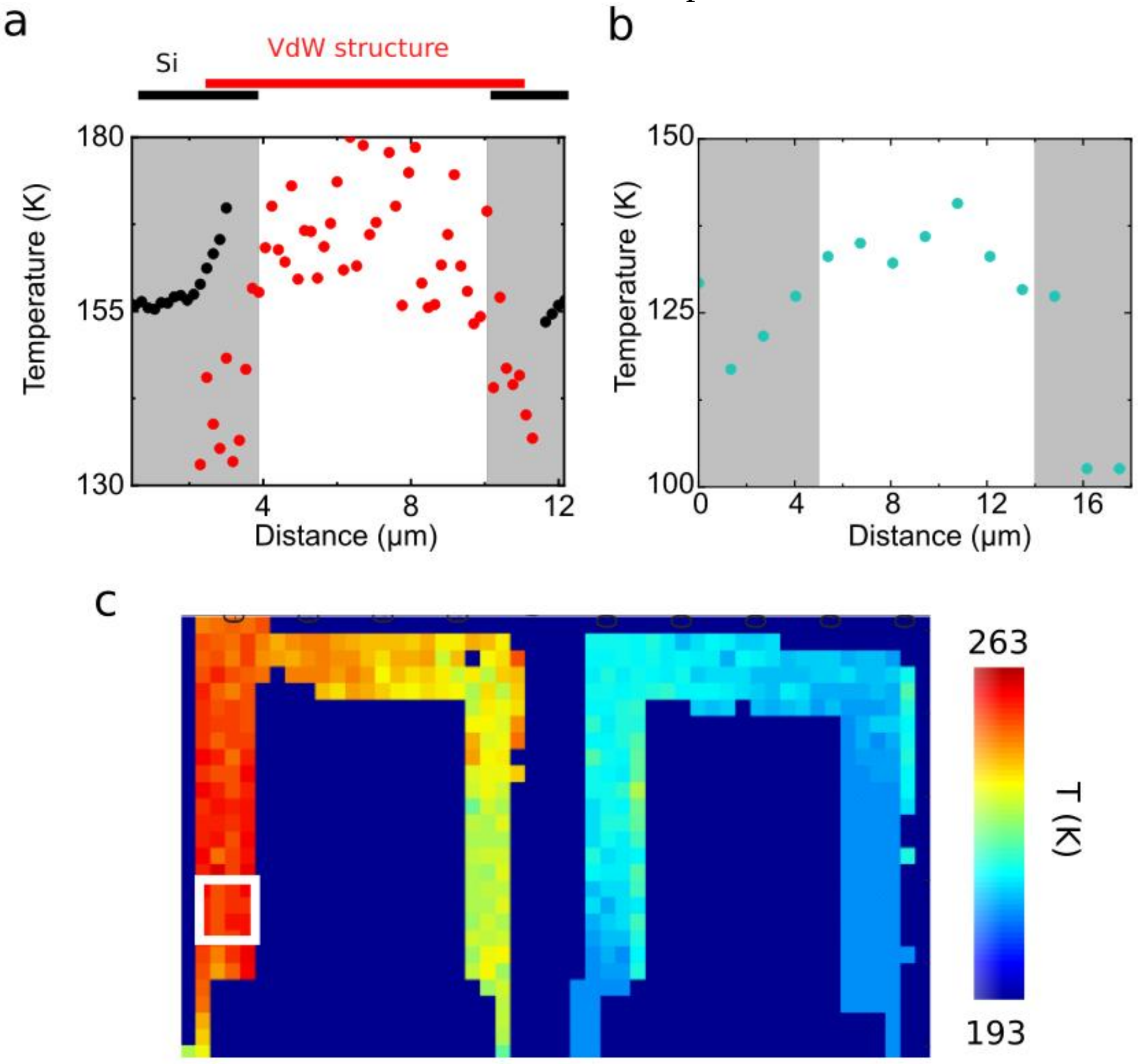

**Figure S6-16: Determination of the standard deviation of the temperatures during the measurements.** a) Temperature of $WSe_2$ (red) and Si (black) at *V*=0 V and $T_{bath}$ =-118 °C along the sample HS1. The grey (white) areas correspond to the supported (suspended) sections. b) Temperature of the Graphite, illustrated in blue at *V*=0 V and $T_{bath}$=-127 °C in Gr1. c) Temperature map of the silicon cantilevers at *V*=6 V and $T_{bath}$=-109 °C for HS1. The white square indicates the area used to measure the standard deviation.

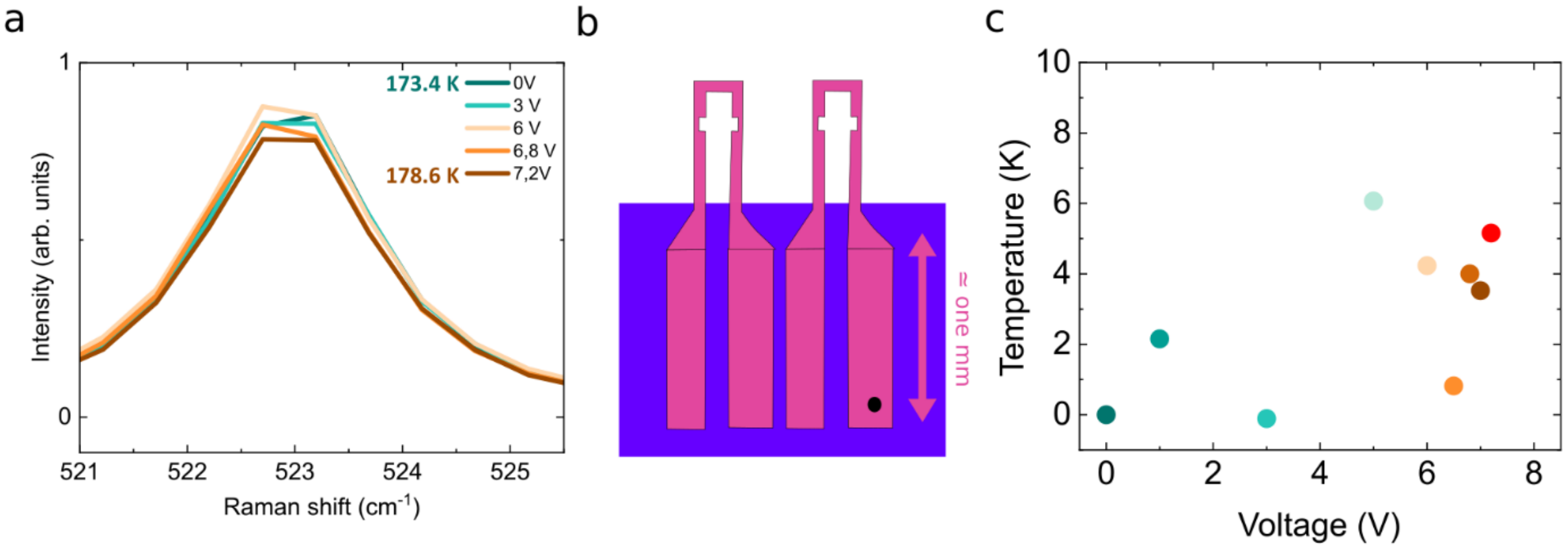

**Figure S6-17: Thermal bath.** a) Stokes Raman spectrum of silicon away from the hot zone for different voltages V. c) Temperatures variations evaluated from the position of the Si peak in a). The black dot in the sketch b highlights the measurement point.

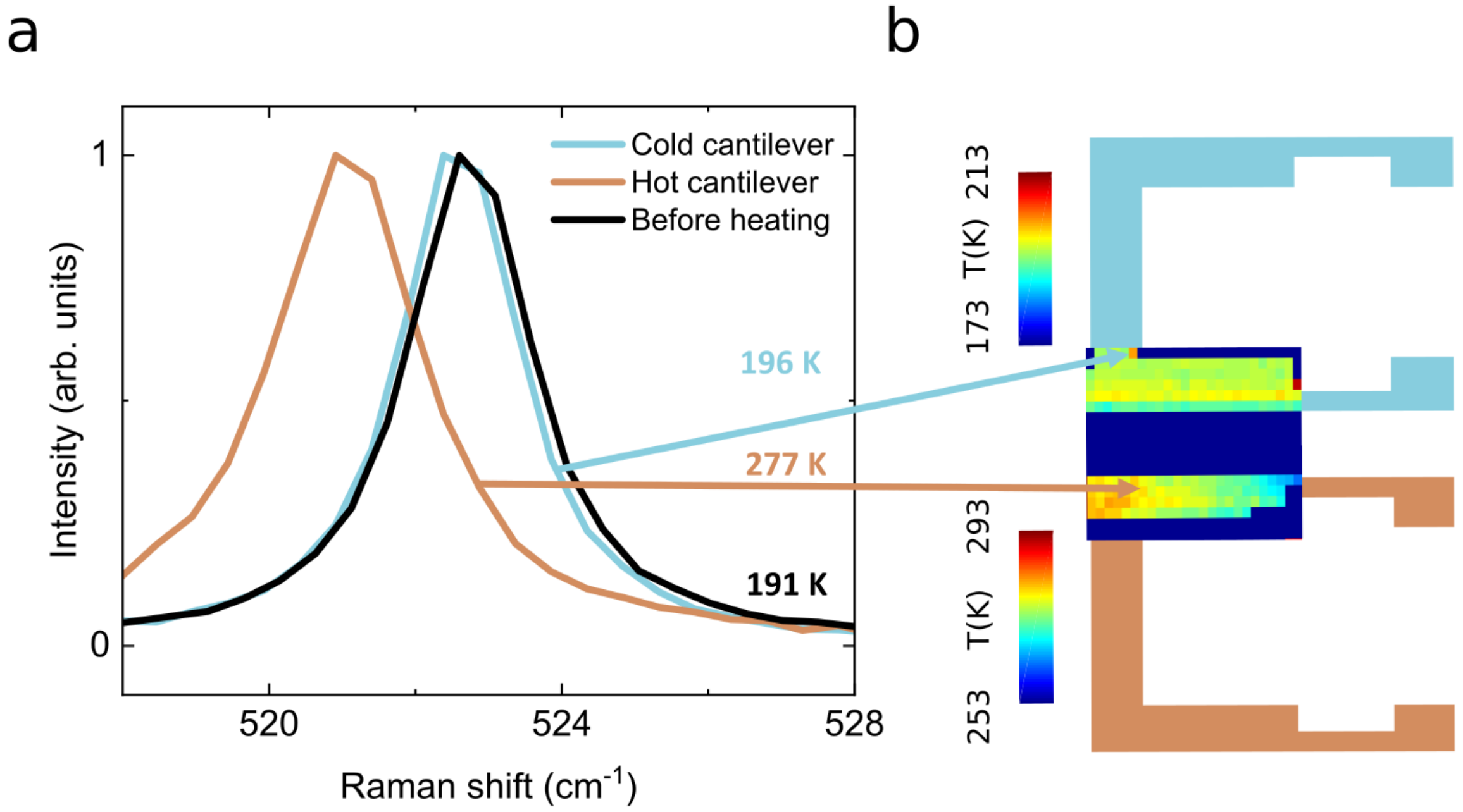

**Figure S6-18: Parasitic thermal path with thermal radiation and thermal conduction through the residual air**. a) Raman spectra of Silicon on the two cantilevers without suspended 2D material with and without Joule heating of the microheater with the corresponding temperatures extracted from the peak position. The different arrows indicate the measurement positions. b) Temperature map along the two cantilevers with Joule heating.

# 7. Temperature dependence of the electrical and thermal conductivity for HS1, HS2 and Gr1.

The majority of materials display a dependence on temperature of their thermal and electrical conductivities. Given the considerable temperature difference across silicon cantilevers (exceeding 100°C), it is imperative to consider this temperature dependence. The electrical conductivity of the microheaters, $\sigma_{Si}$, was determined independently using the initial electrical conditions ($P$ = 4.6 mW, 6.2 mW and 5.6 mW for HS1, HS2 and Gr1, respectively) and a fitting parameter ($\alpha$) from an external electrical measurement:

$$\sigma_{Si} = \alpha(5.10^{-11}T^2 - 10^{-8}T + 4.10^{-5})^{-1}$$

Figure S7-19 a shows the electrical conductivities of silicon for the three samples as a function of temperature. There is a slight discrepancy between the samples, which can be attributed to variations in the manufacturing process. However, they exhibit values that closely aligned with those observed in typical silicon samples. The electrical conductivities of heavily doped silicon, as in our cantilevers, are observed to be higher than those of intrinsic silicon, typically in the range of 1000 S/m. At temperatures below 400 K, the electrical conductivity exhibits a nearly constant behavior with respect to the temperature and decreases slight above this range. It can be concluded that the temperature dependence of $\sigma_{Si}$ is not a significant factor in the system under consideration.

In contrast, the temperature dependence of the thermal conductivity is of significant importance. This temperature dependence is well documented in the literature and it decreases with increasing temperature. The curve of $k_{Si,ref}(T)$ was extracted from the reference [39] and adjusted according to the conductivity of the sample at 200 K as :

$$k_{Si}(T) = k_{Si,ref}(T)\frac{k_{Si}(200K)}{k_{Si,ref}(200K)}$$

With $k_{Si}(200\ K)$ which corresponds to the fitting parameter in Comsol. Figure S7-19 b) shows the thermal conductivity of HS1, HS2 and Gr1, which is between 124 and 156 $W.m^{-1}.K^{-1}$ at room temperature. This finding aligns well with the values reported in the literature, which are typically in the range of 140 $W.m^{-1}.K^{-1}$ [40,41].

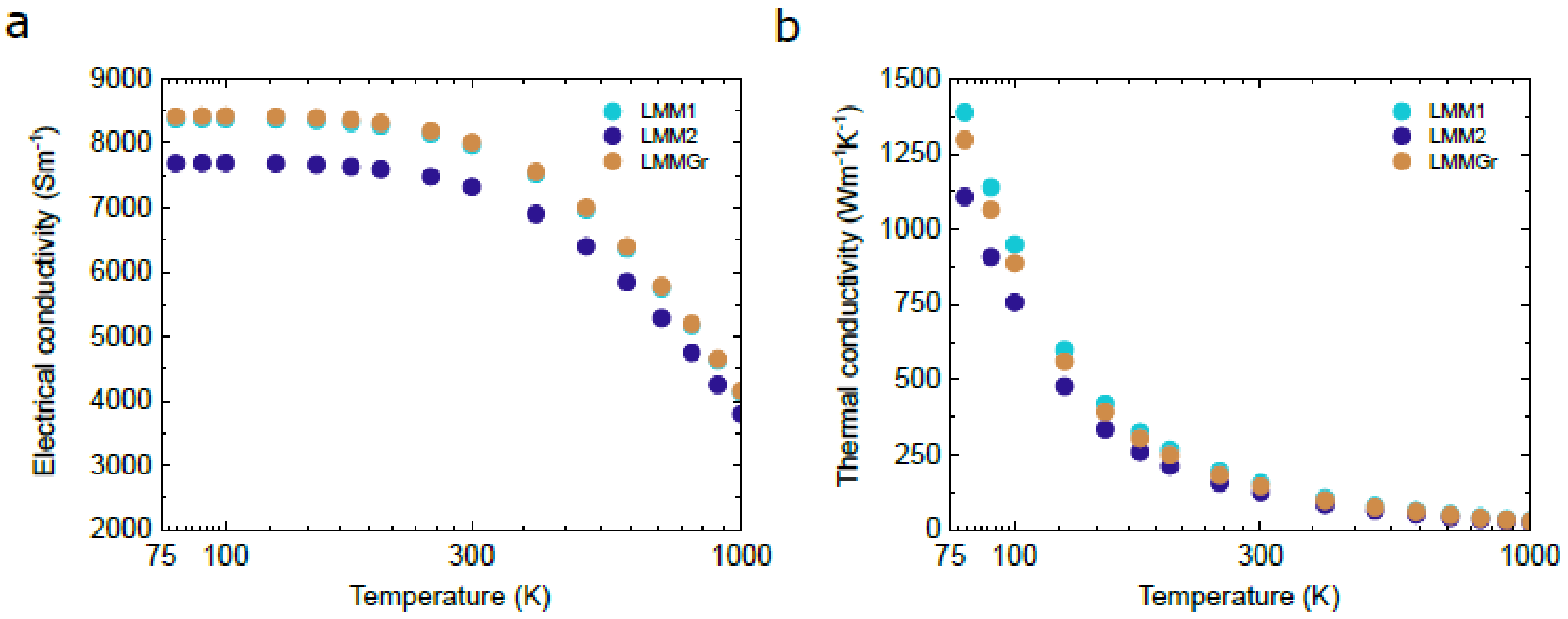

**Figure S7-19: Temperature-dependent conductivities of silicon.** a) Electrical conductivity of silicon as a function of temperature in the three samples. b) Typical thermal conductivity of silicon in the same samples.

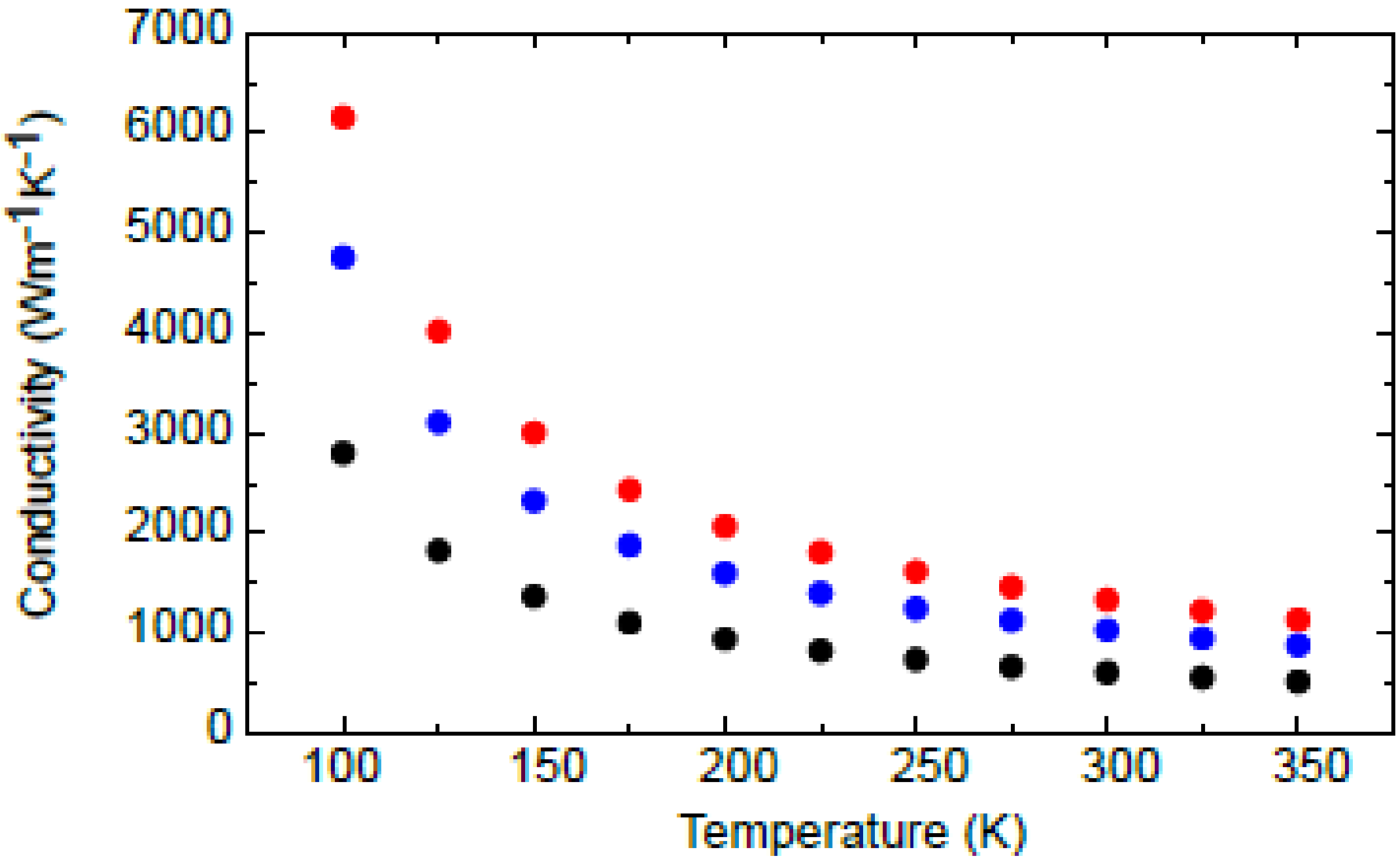

**Figure S7-20: Temperature-dependent thermal conductivity of the vdW heterostructure used for the simulation in the sample HS2.** In black is the curve from ref[42]. The red and blue dots delimit the maximum and minimum of thermal conductivities at each temperature obtained from the simulations for the sample HS2.

# 8. Simulations for GR1: 2-points configuration.

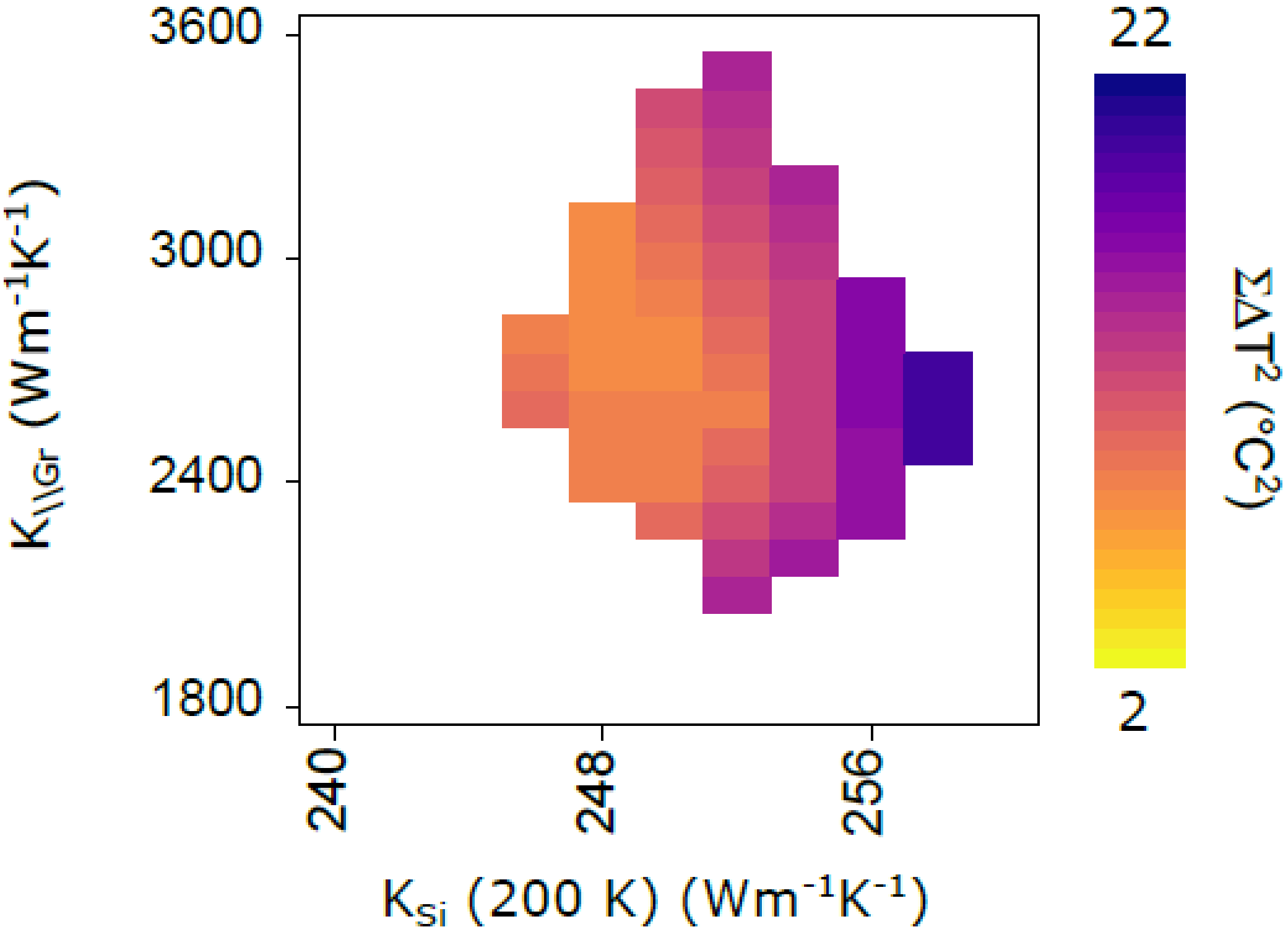

**Figure S8-21: Phase space of the system with the best fitted solutions** (colored region) as a function of $k_{Si}$ and the in-plane $k_{Gr}$ for the sample Gr1.

In this and the following section, we have defined the colored region in the different phase space graphs as the sum of the squares of the temperature differences for the two temperature points or more $\Sigma\Delta T^2 = \sum_{points}(T_{mesured} - T_{simulated})^2$. The white region describes the solution space in which at least one point of the simulated temperature $T_{simulated}$ has a difference to the measured temperature $T_{mesured}$ exceeding the standard deviation for at least one point $(|T_{mesured} - T_{simulated}| > \delta T)$. The coloured region was defined as the region of the available solutions, and within this zone, the lowest value of $\Sigma\Delta T^2$ corresponds to the optimal solution.

This procedure enables the identification of the optimal solution for the given data set. To illustrate, if a single point diverges, $(|T_{mesured} - T_{simulated}| > \delta T)$, this does not necessarily affect the value of $\Sigma\Delta T^2$. Our method addresses this issue.

The area of satisfactory solutions in phase space depends on the number of measurement points used. In the case of Gr1, a satisfactory solution can be obtained with only two points. We deduced from Figure S8-21 that the best solution is for $k_{2D}$=2800$\pm$700 $W.m^{-1}.K^{-1}$.

# 9. Simulations for HS2: temperature dependence of $k_{2D}$.

The temperature gradient measured along the HS2 at a voltage of 8 V is approximately 250 Kelvin. The thermal conductivity $k_{2D}(T)$ varies considerably within this range. This dependence can be derived directly from the temperature profile. Considering a bar of a material of length L, between two temperatures, $T_{hot}$ and $T_{cold}$, it is possible to define the temperature profile in accordance with Fourier's law. To obtain the temperature along the x-longitudinal axis, it is possible to introduce a temperature dependence such as $k_{2D}(T) = cT^{\alpha}$. The temperature profile is then written as follows [43] :

$$T(x) = \left[\frac{x}{L} T_{cold}^{\alpha+1} + \left(1 - \frac{x}{L}\right) T_{hot}^{\alpha+1}\right]^{\frac{1}{\alpha+1}}$$

In Figure 4c, the temperature profile of the sample HS2 is quasi linear and corresponds to a coefficient α close to -1. It matches the expected behavior and experimental data obtained in reference [42].

A temperature dependence for $k_{2D}(T)$ was included in the COMSOL model. This model is based on the experimental values of $k_{2D,ref}(T)$ as reported in reference [42]. Thus, $k_{2D}(T)$ is defined as:

$$k_{2D}(T) = k_{2D,ref}(T) \frac{k_{2D}(190K)}{k_{2D,ref}(190K)}$$

Nevertheless, the inclusion of the temperature dependence in $k_{2D}$ has a minimal impact on the conductivity value of the 2D material at room temperature, as shown in Figure S9-22 when comparing the thermal conductivity with temperature dependence at 300K and the thermal conductivity without temperature dependence We can compare at 300 K which corresponds to the mean of the vdW structure temperature.

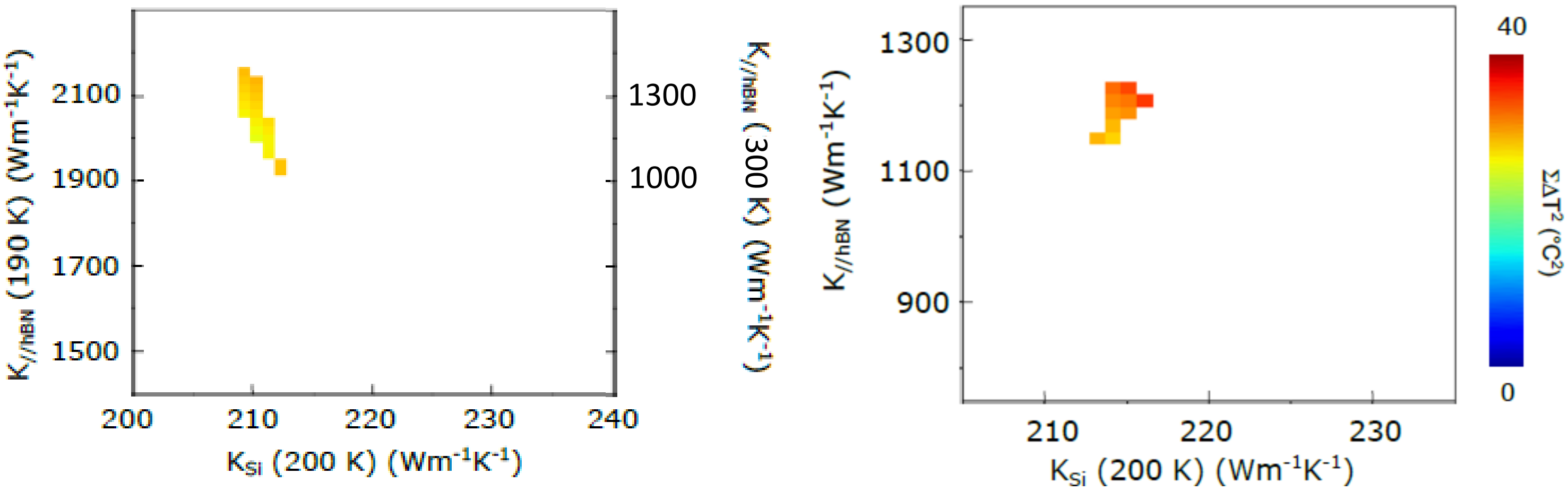

**Figure S9-22: Simulations for the sample HS2** and phase space of the converging solutions a) with (left) and b) without (right) temperature dependence of $k_{2D}$.

# 10. Simulations for HS2: out-of-plane thermal conductivity

Figure S10-23 shows the optimization of the simulations with measurements of the sample HS2 for a range of out-of-plane thermal conductivities of the 2D material $k_{2D,\perp}$. It is not possible to achieve convergence for values of $k_{2D,\perp} = 2\ W.m^{-1}.K^{-1}$. The solutions are obtained for $k_{2D,\perp} = 5\ W.m^{-1}.K^{-1}$ and above. If $k_{2D,\perp}$ is greater than $5\ W.m^{-1}.K^{-1}$, the in-plane $k_{2D}$ value is unaffected by the out-of-plane thermal conductivity of the material. This leads to the conclusion that the value of the out-of-plane thermal conductivity should be around $5\ W.m^{-1}.K^{-1}$. The table below shows the out-of-plane thermal conductivity values reported for hBN in the literature. The average value is close to $5\ W.m^{-1}.K^{-1}$, further validating our measurements.

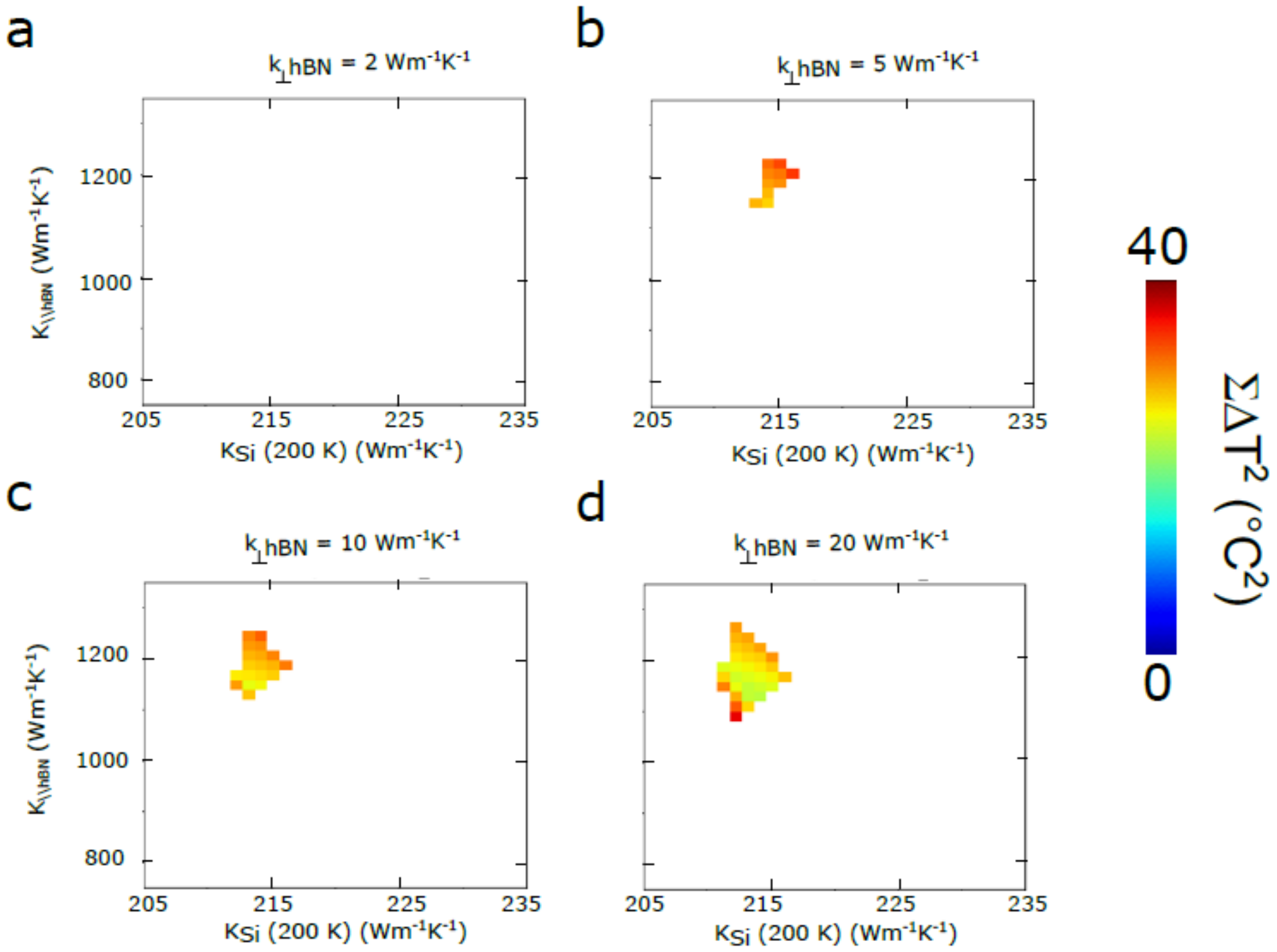

**Figure S10-23: Simulations for the sample HS2.** Phase space of the system with the fitted solutions (colored region) as a function of $k_{Si}$ and the in-plane $k_{hBN}$ for the sample HS2 at different out-of-plane thermal conductivities $k_{\perp hBN}$. a) $k_{\perp hBN}$=2 $W.m^{-1}.K^{-1}$. b) $k_{\perp hBN}$=5 $W.m^{-1}.K^{-1}$. c) $k_{\perp hBN}$=10 $W.m^{-1}.K^{-1}$. d) $k_{\perp hBN}$=20 $W.m^{-1}.K^{-1}$.

**Supplementary table 10a : Out of plane thermal conductivity of others 2D materials from literature**

| Thermal conductivity (W/m/K) | Material | Temperature | Layers | Simu/Exp Suspendue or not | Interface conductance (MW/m2/K) | Measure setup | Ref |
| --- | --- | --- | --- | --- | --- | --- | --- |
| 4.4<br>3.8<br>2.8<br>2.5 | MoS2<br>WS2<br>MoSe2<br>WSe2 | Tamb | Bulk | Exp ( Non) | / | Thermoreflectance (Change with the modulation frequency) | [44] |
| 2<br>2 | MoS2 | Tamb | Bulk | Exp (Non) | 26 MoS2/Al<br>20 | TR-MOKE<br>Thermoreflectance | [45] |
| | MoS2<br>MoSe2 | Tamb | 1L<br>1L | Exp (Non) | 0.44 MoS2/Au<br>0.09 MoSe2/SiO2 | | [46] |
| 3.5 | MoS2 | Tamb | Bulk | Simu | | | [47] |
| 1.5 | WSe2 | Tamb | Bulk | | | Thermobridge | [48] |

# Supplementary table 10b : Out-of-plane thermal conductivity of hBN from literature

| Thermal conductivity (W/m/K) | Isotope/Non-isotope | Temperature | Layers | Simu/Exp | Measure setup | Ref |
| --- | --- | --- | --- | --- | --- | --- |
| 3,5<br>4,5<br>3,3 | 10<br>11 | Tamb<br>Tamb<br>Tamb | Bulk | Exp | Thermoreflectance | [42] |
| 8.1<br>0.2 | | Tamb | 585 nm<br>7 nm | Exp | $3\omega$ style | [49] |
| 2 | | Tamb | Bulk | Exp | | [50] |
| 5.2 | | Tamb | Bulk | Exp | Thermoreflectance | [51] |
| 5,5 | | Tamb | Bulk | Simu | Thermoreflectance | [52] |

# 11. Simulations for HS1: thermal contact simulation

Figure S11.24 shows the convergence of the fitting solutions at different $k_{2D}$ and $k_{Si}$, the thermal conductivities of the two materials for the sample HS1, with three different values of thermal conductivity at the interface $k_{interface}$. The interface is defined and simulated according to the specifications shown in Figure S11-24. Figure S11-24 b illustrates a perfect circle within the phase space of the solutions, while Figures S11-24 a and S11-24 c show imperfect circles. In cases a and c, the temperature is closely aligned with the experimental values for one material but divergent for the other one. To interpret the results, it is useful to make an analogy with optics and the astigmatism of an optical beam through a lens. A light beam without astigmatism generates a perfect circle, while a beam with astigmatism produces misshapen circles. Astigmatism can be attributed to the presence of an additional angle (or additional parameter) between the plane and the direction of the beam. The $k_{interface}$ appears to behave in a manner analogous to this third parameter. Based on these considerations, we consider the scenario where $k_{interface}$= 1.4 $W.m^{-1}.K^{-1}$ to be the most accurate.

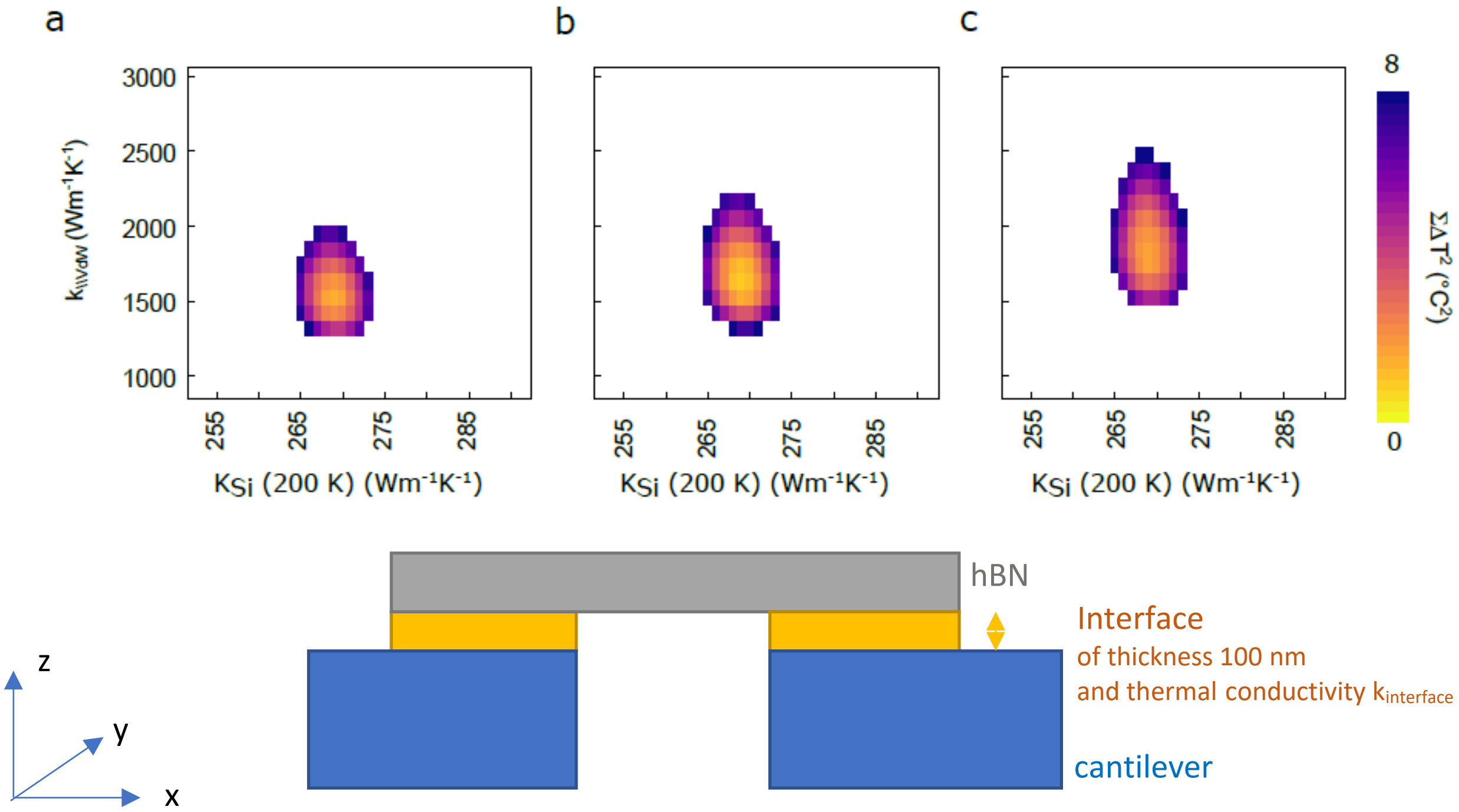

**Figure S11-24: Simulations for the sample HS1.** Phase space of the system with the correct solutions (colored region) as a function of $k_{Si}$ and in-plane $k_{hBN}$ for the sample HS1 at different contact thermal conductivity $k_{interface}$. a) $k_{interface}$=1 $W.m^{-1}.K^{-1}$. b) $k_{interface}$=1.4 $W.m^{-1}.K^{-1}$. c) $k_{interface}$=2 $W.m^{-1}.K^{-1}$.

$k_{interface}$ is the conductivity of an additional material, sandwiched between the hBN and the cantilever in order to simulate the thermal interface contact.

The electrical conductivity is equal to the 2D material's electrical conductivity (insulating for hBN).

For the interface, the thermal conductivity along x and y is 0 $W.m^{-1}.K^{-1}$ to eliminate parasitic thermal transport and the vertical thermal conductivity is $k_{interface}$.

# 12. Thermal conductivity of hBN and graphene in the literature.

In recent years, several techniques have been employed to measure the thermal conductivity of van der Waals (VdW) materials. Some techniques require the use of supported materials, while others require the use of suspended samples, which ultimately leads to different thermal conductivities. Furthermore, the influence of temperature, sample thickness and the isotopic nature of the materials on thermal conductivity must not be ignored. The exceptionally high value of the thermal conductivity observed in one of our samples ($k_{2D} = 1650$ $W.m^{-1}.K^{-1}$ in HS1) is explained here. We conclude that our configuration for HS1 is favorable for a high value of $k_{2D}$.

**Supported/suspended:** As shown in Figure 2c, supported samples have overall lower thermal conductivities than suspended samples. This is obvious for graphene, with a ratio of 3 between the supported and suspended cases. For hBN, we extract a ratio of 1.7 with an analogous comparison. Similar comparisons have been made in previous studies collected on different 2D materials, in Figure S12-25, with an overall ratio of about 2.7 between suspended and supported samples. In addition, we compared the thermal conductivity of exfoliated isotopically pure hBN of a supported sample measured by modulated thermoreflectance (MTR) with the ones measured on the suspended samples. The exfoliated flake on the support measured by MTR has a thermal conductivity of 470 $W.m^{-1}.K^{-1}$ at room temperature, i.e. there is a ratio of 3 between this value and the value obtained with the suspended flakes measured with the microheater configuration, which is reasonably expected according to the literature.

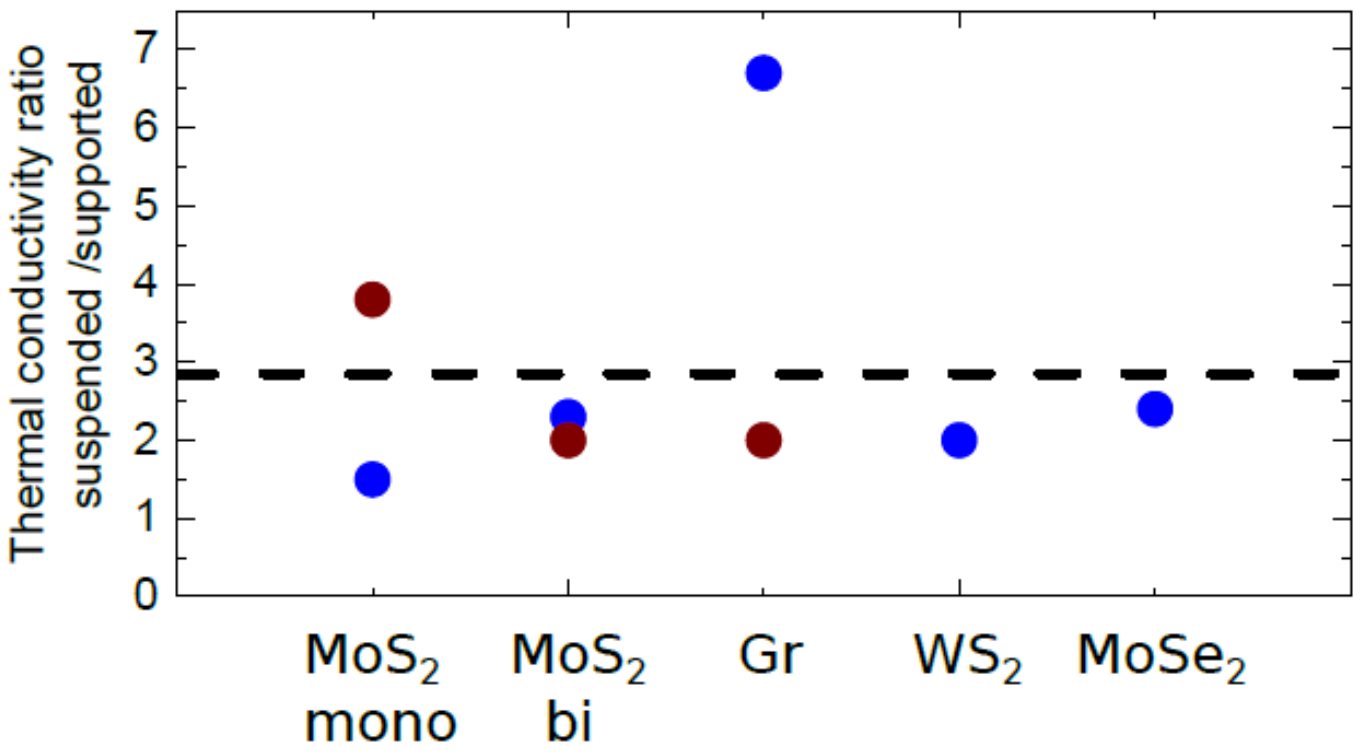

**Figure S12-25: Compilation of the ratio of the thermal conductivity observed on the suspended and supported samples.** Each of these ratios was carried out in the same article with very similar samples each time. The references are provided in the table below. In blue are the experimental data, and in brown the theoretical work.

**Supplementary table 12a : Suspended/supported**

| Thermal conductivity (suspended/supported) in $W.m^{-1}K^{-1}$ | Ratio | Temperature | Layers and material | Simu/exp | Ref |
| --- | --- | --- | --- | --- | --- |
| 117/31<br>95/47 | 3.8<br>2.0 | Tamb | 1L Mos2<br>2L MoS2 | Simu | [53] |
| 2500/370 | 6.7 | Tamb | 1L Graphene CVD | Raman | [54] |
| 1200/600 | 2.0 | Tamb | 1L Graphene | Simu | [55] |
| 63/32 | 2.0 | Tamb | 1L Ws2 | PL | [56] |
| 84/55<br>59/24<br>77/34<br>42/17 | 1.5<br>2.4<br>2.3<br>2.4 | Tamb | 1L MoS2<br>1L MoSe2<br>2L Mos2<br>2L Mose2 | Raman | [46] |

**Isotopic purity:** The thermal conductivities of isotopic two-dimensional materials are typically higher than those of their natural counterparts. In reference [57], the authors performed thermal conductivity measurements at different isotopic concentrations in Graphene and discovered that pure isotopes exhibited thermal conductivity values twice those of natural carbon-based materials. Figure S12-26 shows that isotopically pure hBN exhibits higher thermal conductivity than natural hBN. We compare the thermal conductivity of exfoliated commercial hBN and exfoliated isotopically pure hBN with modulated thermoreflectance on supported samples. The thermal conductivity measured at room temperature was approximately 250 and 284 $W.m^{-1}.K^{-1}$ for natural hBN and 470 $W.m^{-1}.K^{-1}$ for isotopic hBN, respectively. The complete experimental description for natural hBN is provided in reference [58]. The thermal conductivity is observed to double from the utilization of an isotopic material.

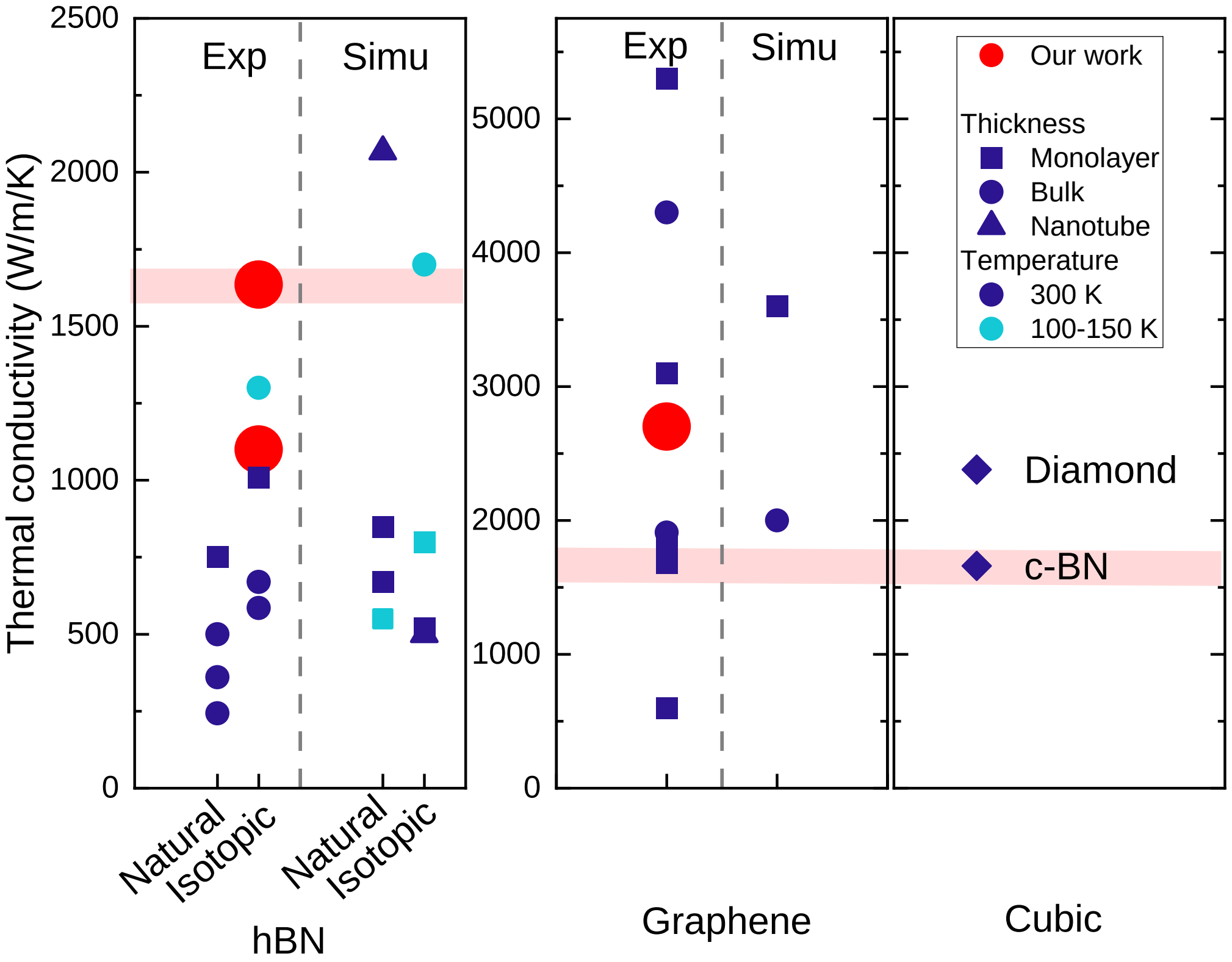

**Figure S12-26: Comparative analysis of hBN and graphene/graphite thermal conductivities** from the existing literature with the thermal conductivities evaluated in this study. We separate experimental and simulated measurements, isotopic and natural materials, ambient and low-temperature measurements, as well as the different thicknesses of the 2D materials. This graphic encompasses a multitude of thermal conductivity measurement techniques. All data and references are detailed in the table below.

# Supplementary table 12b : In-plane thermal conductivity of hBN- graphene/graphite and different TMDs from literature

| Material | Thermal conductivity (W/m/K) | Suspended/ supported | Isotope | Temperature | Thickness | Typical size | Setup | Ref. |
|---|---|---|---|---|---|---|---|---|
| hBN | 585<br>550<br>408<br>1300 | Sup | 10<br>11<br><br>10/11 | 300 K<br>300 K<br>300 K<br>Tmax | Bulk | mms | Thermoreflectance | [42] |
| hBN | 450 | Sup | | 300 K | Bulk | | Method 3ω | [59] |
| hBN | 315 | Sup | | 300 K | Bulk | | Thermoreflectance | [51] |
| hBN | 242 | Sup | | 300 K | 4L | | Pump probe | [60] |
| hBN | 1009<br>958 | Sus | 11<br>10 | 300 K | 1L<br>1L | 3.8 µm | Optothermal Raman | [61] |
| hBN | 751 | Sus | | 300 K | 1L | 3.8 µm | Optothermal Raman | [23] |
| hBN | 670 | Sus | 10 | 300 K | 11L | 5 µm | Optothermal Raman | [24] |
| hBN | 484 | Sus | | 300 K | 2L | 3 µm | Thermobridge | [62] |
| hBN | 360 | Sus | | 300 K | 11L | 7.5/6.5 µm | Thermobridge | [63] |
| hBN | 350 | Sus | 11 | 300 K | MWNT | 6 µm | Thermobridge | [64] |
| hBN | 243 | Sus | | 300 K | 9L | 7µm | Raman | [22] |
| | | | | | | | | |
| hBN | 2067 | | | 300 K | BNNR | | Simu | [65] |
| hBN | 1650<br>900 | | 10 | Tmax | SWNT | | Simu | [66] |
| hBN | 1160 | | | | Bulk | | Simu | [67] |
| hBN | 670<br>730 | | 11<br>11 | | 1L | | Simu | [68] |
| hBN | 1700<br>600 | | | 125 K<br>300 K | | | Simu | [42] |
| hBN | 550<br>800<br>520 | | <br>11<br>11 | Tmax<br>Tmax<br>300 K | 1L<br>1L<br>1L | | Simu | [69] |
| hBN | 550 | | | | Bulk | | Simu | [70] |
| hBN | 50–500 | | 11 | 300 K | BNNT | | Simu | [71] |
| Material | Thermal conductivity (W/m/K) | Suspended/ supported | Isotope | Temperature | Thickness | Typical size | Setup | Ref. |
| Gr | 1910* | Sup | | 300 K | Bulk | | Simu | [72]* |
| Gr | 1900 | Sup | | 300 K | Bulk | | Thermoreflectance | [51] |
| Gr | 1680 | Sup | | 300 K | 1L | | | [73] |
| Gr | ~1000<br>~500 | Sup | | 300 K | 36L<br>1L | | bridge | [74] |
| Gr | 160<br>1000 | Sup | | 300 K | 1L<br>36L | | Electric heat spreader | [75] |
| Gr | 840<br>1100 | Sup<br>Sus | | 300 K | 1L | | Raman | [76] |
| Gr | 695 | Sup | | 300 K | 1L | | FTDR | [77] |
| Gr | 636 | Sup | | 300 K | 1L | | Pump probe | [60] |
| Gr | 600 | Sup | | 300 K | 1L | | Microbridge | [78] |
| Gr | 370<br>2500 | Sup<br>Sus | | 350 K | 1L | | Raman | [54] |
| Gr | 365 | Sup | | 300 K | 1L | | Raman | [79] |
| Gr | 308 | Sup | | 300 K | 5L | | Raman | [80] |
| Gr | 4840-5300 | Sus | | 300 K | 1L | 3 µm | Raman | [16] |
| Gr | 4300 | Sus | | 300K | 8.5 µm | mm | Thermobridge | [81] |
| Gr | 4000 | Sus | 13/12 | 320 K | 1L | | Raman | [57] |
| Gr | 2700 | Sus | | 300 K | 1L | | Raman | [82] |
| Gr | 2600-3100 | Sus | | 300 K | 1L | µm | Raman | [83] |
| Gr | 370<br>2500 | Sup<br>Sus | | 350 K | 1L | 3.8 µm | Raman | [54] |
| Gr | 1875 | Sus | | 350 K | 1L | | Raman | [84] |
| Gr | 1800 | Sus | | 300 K | 1L | 2.6 µm<br>6.6 µm | Raman | [85] |
| Gr | 1800 | Sus | | 300 K | 1L | | Raman | [86] |
| Gr | 840<br>1100 | Sup<br>Sus | | 300 K | 1L | | Raman | [76] |
| Gr | 600 | Sus | | 300 K | 1L | | Raman | [87] |
| | | | | | | | | |
| Gr | 3600<br>2200<br>2000 | Simu | | 300 K | 1L<br>2L<br>Bulk | | | [88] |
| Material | Thermal conductivity (W/m/K) | Suspended/ supported | Isotope | Temperature | Thickness | Typical size | Set-up | Ref. |
| $MoSe_2$ | 20 | Sus | | 300 K | 2L | 7.5µm | Raman | [89] |
| $MoS_2$<br>$WS_2$<br>$MoSe_2$<br>$WSe_2$ | 82<br>120<br>35<br>42 | Sup | | 300 K | Bulk | | Thermoreflectance | [44] |
| $MoS_2$ | 80 | Sup | | 300 K | Bulk | | Thermoreflectance | [51] |
| $MoS_2$ | 62<br>15 | Sup | | Tmax<br>300 K | Bulk | | Thermobridge | [90] |
| $MoS_2$ | 85-100 | Sup | | 300 K | Bulk | | TR magneto-optic Kerr effect | [45] |
| $MoS_2$ | 34.5 | Sup | | 300 K | 1L | | Raman | [91] |
| $MoS_2$<br>$MoSe_2$<br>$MoS_2$<br>$MoSe_2$ | 84<br>59<br>55<br>24 | Sus<br>Sus<br>Sup<br>Sup | | 300 K<br>300 K<br>300 K<br>300 K | 1L<br>1L<br>1L<br>1L | | Optothermal Raman | [46] |
| $MoS_2$ | 44-50 | Sus | | 300 K | 4L | | Thermobrigde | [92] |
| $WSe_2$ | 124 | Sup | | 300 K | Bulk | | Thermobridge | [48] |
| $WS_2$ | 63 | Sus | | 300 K | 1L | | PL | [56] |
| $WS_2$ | 32 | Sup | | 300 K | 1L | | PL | [56] |
| $WS_2$ | 120 | Sus | | 300 K | 1L | | Raman | [93] |
| $MoS_2$ | 90 | Sus | | 300 K | 1L | | Raman | [93] |
| $WSe_2$ | 75 | Sus | | 300 K | 1L | | Raman | [93] |
| $MoS_2$ | 68 | Sup | | 300 K | 5L | | Raman | [80] |
| $MoS_2$ | 40 | Sus | | 300 K | 12L | | Raman | [94] |
| $MoSe_2$ | 105 | Sus | | 300 K | 1L | | Optomechanic | [95] |
| $MoS_2$ | 73 | Simu | | 400 K | Bulk | | | [47] |

**Supplementary table 12c : Thermal conductivity of cubic structure from literature**

| Article | Thermal conductivity (W/m/K) | Isotope/Non-iso | Temperature (K) | Layers | Simu/Exp |
|---|---|---|---|---|---|
| [96] | 1660<br>1650 | 11<br>10 | Tamb<br>Tamb | Bulk c-BN | Exp |
| [97] | 2380 | | Tamb | Diamond | Exp |

**Thickness of the material:** As shown in Figure S12-25, the overall thermal conductivities (represented by the dots) are typically higher than those observed for monolayers (represented by the squares) in Graphene/graphite. In light of the findings from the study by Balandin et al.[16], the scientific community has anticipated that monolayer materials will exhibit a thermal conductivity that exceeds that of the bulk material. Within the community, this statement, the distinction between the two types of materials, has become less clear-cut, and the highest thermal conductivity is now observed in solid materials [81]. This may be attributed to the inherent challenges associated with measuring the thermal conductivity of monolayers. Recently, a reverse trend has been observed for TMDs[89]. The thermal conductivity of our thick samples' is higher than that of previously measured monolayers. Moreover, the results of our experiments indicate that the thinnest sample exhibits a lower conductivity than the thickest sample. The data suggest that the thermal conductivity is higher for thicker hBN. However, further investigation is required to confirm this hypothesis.

**Measurement temperature:** The maximum thermal conductivity in VdW materials is measured around 100 K [81,98]. In HS1, thermal conductivity is measured at around -50 °C and for Gr1, it is around -40 °C. These temperatures are slightly lower than the ambient temperature. Thermal conductivity in HS2 is measured between 120 and -100°C. Thermal conductivity is higher for measurements at low temperatures. This is why the measured values are expected to be slightly higher than the ambient temperature references, but the effect should be negligible.

# 13. Thermoreflectance on the supported isotopic hBN

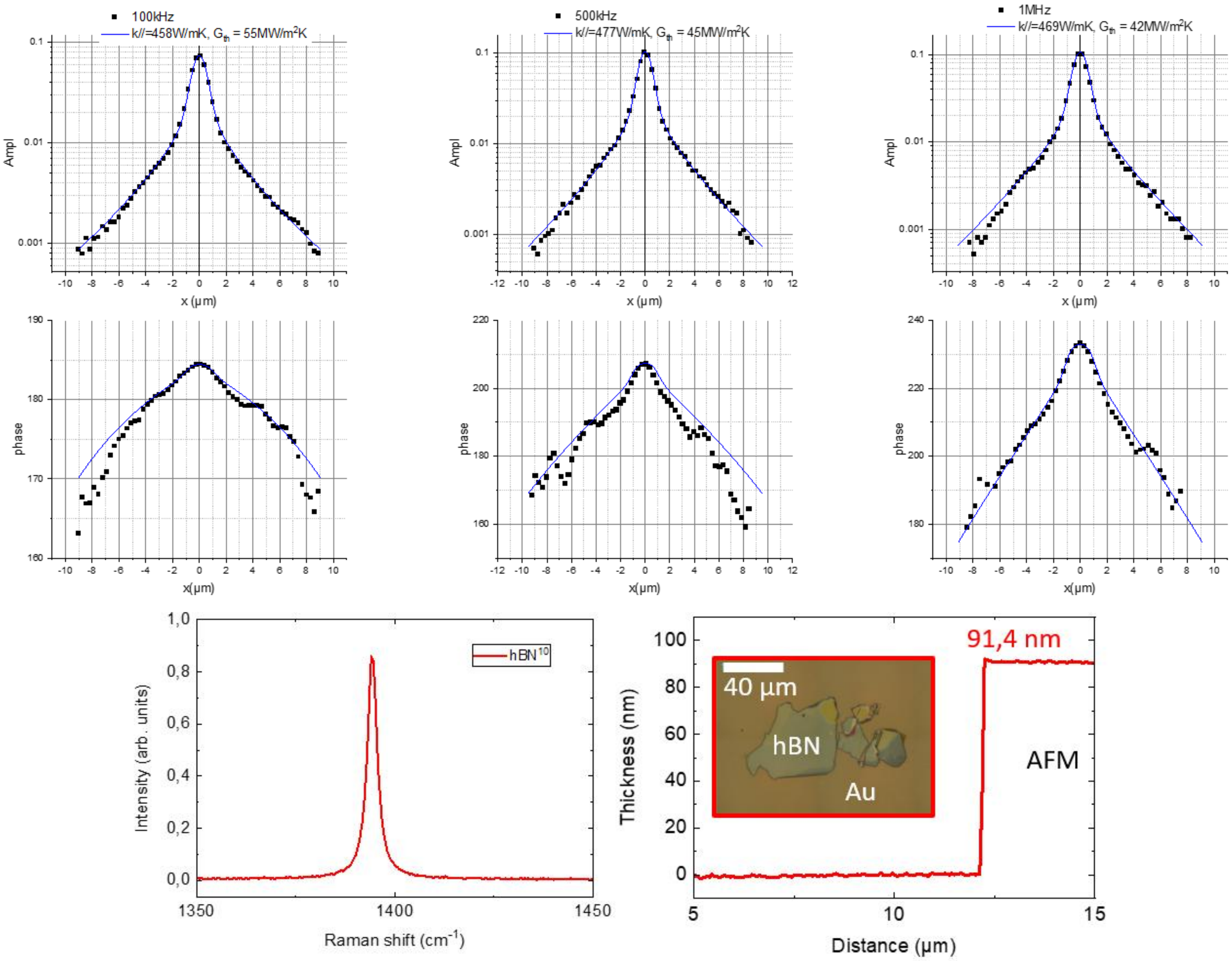

**Figure S13-27 Thermoreflectance measurement** reported in a thick flake of isotopic hBN deposited on a gold layer.

A study was carried out to measure and simulate the modulated thermoreflectance (MTR) of an analogous flake of hBN isotope. Details of the methodology are described in the reference [58]. We use a pump laser (green laser $\lambda$=532 nm at $P$~1 mW) modulated at a frequency in the range 100 Hz-1 MHz, and measure the variation of the reflectivity of a probe laser (bleu laser $\lambda$= 483nm at $P$~150 µW) as a function of their relative distance. The probe laser exhibited a response profile, as shown in the different graphics of Figure S13-27, related to the temperature gradient induces by the pump beam. We perform measurements at different frequencies of the laser modulation allowing to change the thermal diffusion length into the hBN. The amplitude and phase of the signal are plotted for each frequency measurement. Data are analyzed by solving a three-dimensional theoretical model of classical heat transport describing the temperature distribution in multilayered samples, heated by an intensity-modulated Gaussian laser beam, including both lateral and vertical heat diffusion [99]. The measurements fitting is conducted by including a surface thermal conductance $G_{th}$ on the 91 nm layer of hBN isotope. The out-of-plane value of $k_{hBN}$ was set to 5 $W.m^{-1}.K^{-1}$, and $G_{th}$ and $k_{hBN//}$ were used as fit parameters. The resulting values for $G_{th}$ and $k_{hBN//}$ were approximately 47 $MW.m^{-2}.K^{-1}$ and 470 $W.m^{-1}.K^{-1}$, respectively. Analogous MTR measurements of non-isotopic hBN flakes of slightly lower thicknesses (30-40 nm) have been already reported in literature [100]resulting in lower $k_{hBN//}$ values, of the order of 250 $W.m^{-1}.K^{-1}$, almost twice lower than what extracted for the isotopic hBN flake.

# 14. Example of spectra during the measurements (Figure 4a)

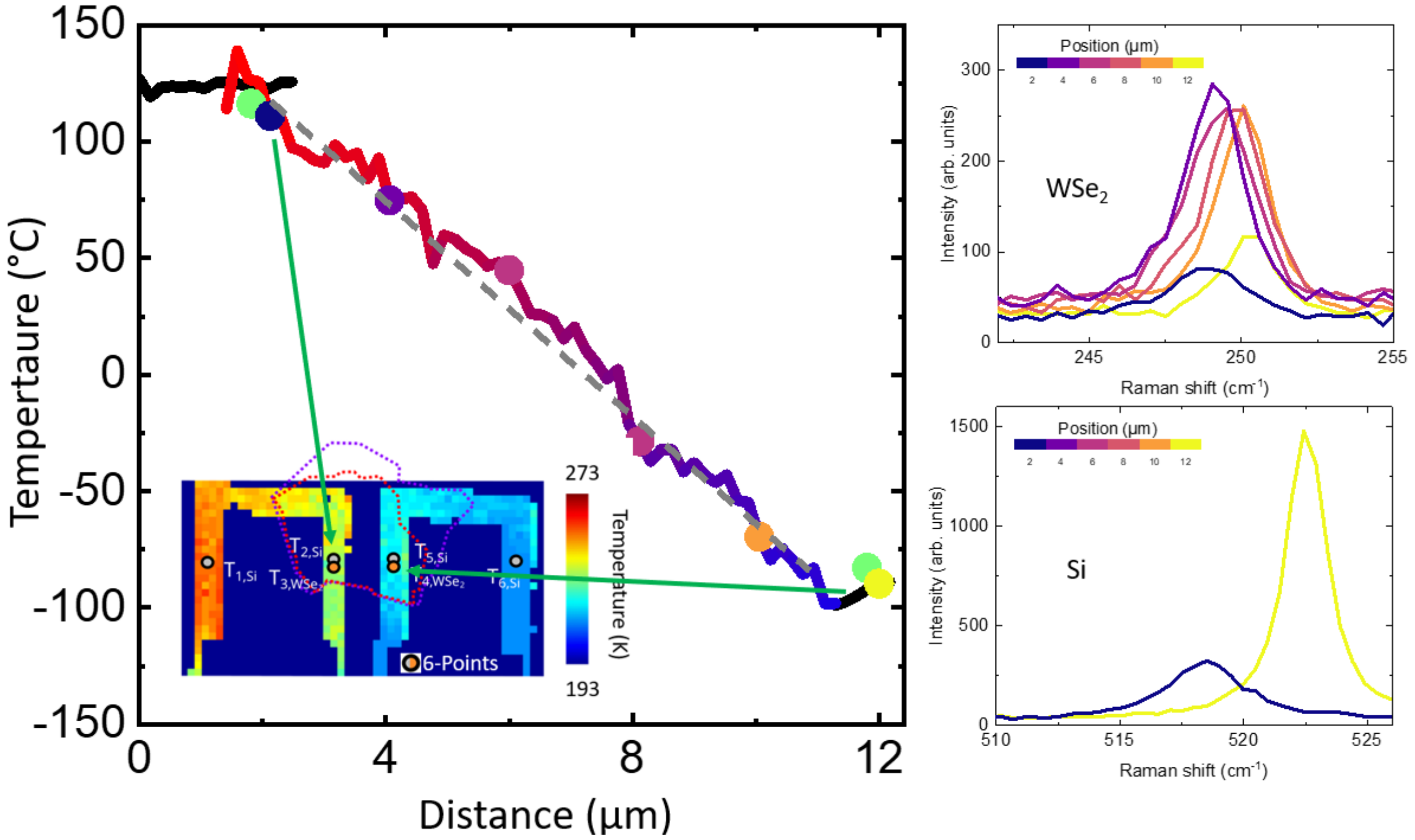

**Figure S14-28 The different Raman spectra** reported for the sample HS2 for the different materials along the measurement of Figure 4a. The points used for the thermal conductivity are average values obtained at the area localized by the different point in the inset.

# 15. A reversed temperature bias in Figure 4e

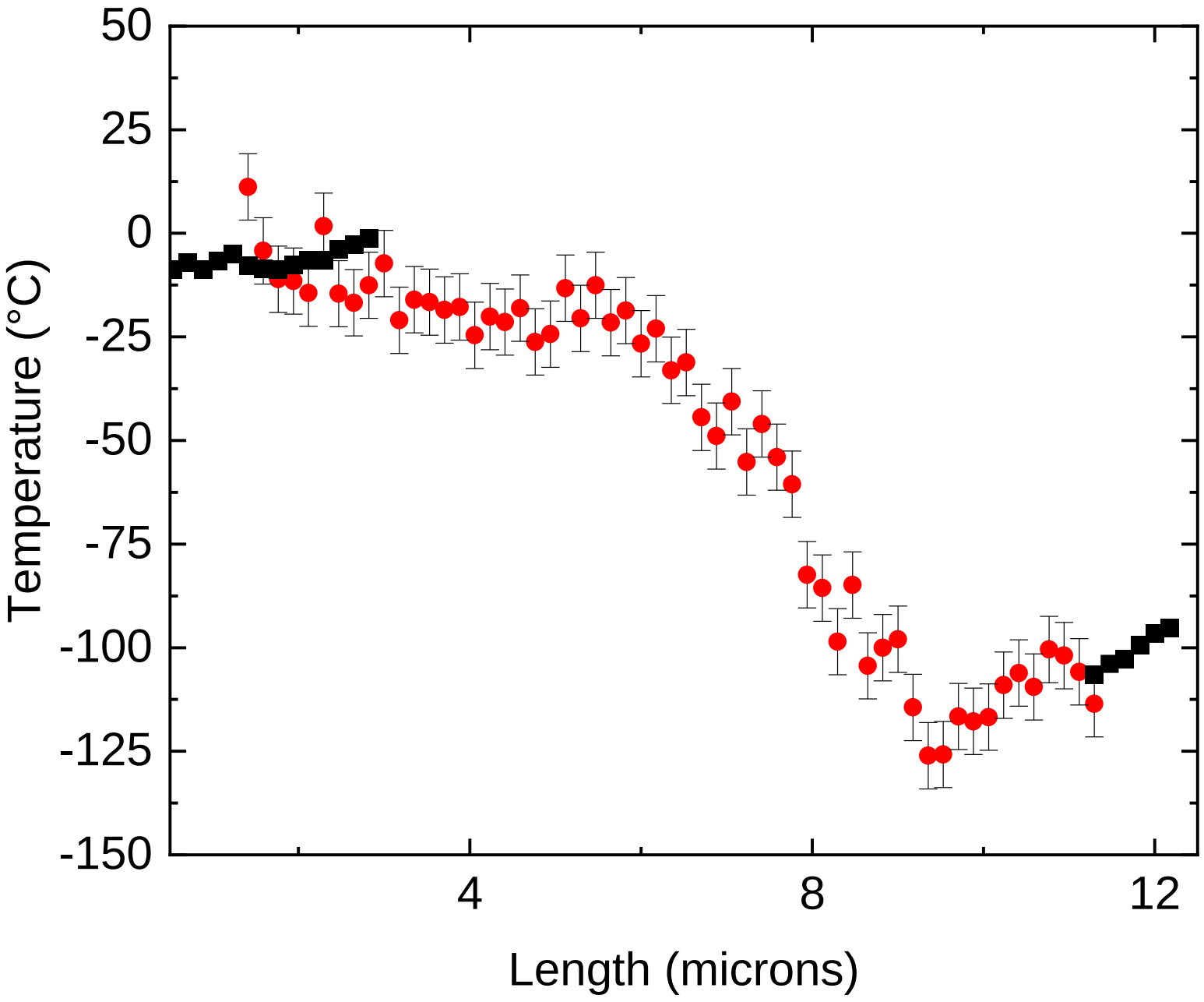

**Figure S15-29 An apparent temperature reverse bias within the non-linear temperature profile regime** reported for the sample HS2. It is the same data as Figure 4e with uncertainty and more details.

The apparent reversed temperature bias near the cold end in Figure 4e is indeed an intriguing observation that may warrant further investigation if confirmed. At this stage, however, we believe the effect remains within the bounds of experimental uncertainty and cannot be conclusively interpreted unless reproduced consistently. As shown in the expanded plot below, the deviation occurs over only a few data points around $x = 10$ µm, with an amplitude of roughly two standard deviations, suggesting a small signal close to the measurement noise rather than a genuine temperature inversion.

Regarding the concern about a possible violation of the second law of thermodynamics, we offer the following points for clarification:

**The system is not isolated**; it is continuously driven out of equilibrium by optical heating at one contact.

**Heat transport in such mesoscopic structures involves both forward and backward phonon fluxes**, analogous to the Landauer picture for electronic conduction. This highlights that the interpretation of heat flux can be more complex than the macroscopic formulation of the second law and requires considering detailed phonon interactions.

The **apparent local reversal** may simply reflect **complex phonon population dynamics**, involving diverse branches, energies, and momenta, rather than an actual decrease in entropy. In regimes approaching phonon hydrodynamics, simplified models such as the SMA become inadequate.

**Related phenomena**, including local phonon cooling or parametric squeezing, for example, the one that have been reported in graphene optomechanical systems [101]and other quantum systems. Raman processes themselves can pump or cool specific phonon modes through Stokes and anti-Stokes interactions, illustrating how localized phonon cooling may occur.

**Raman thermometry probes primarily the optical phonon population**, which may transiently decouple from acoustic phonons in a nonlinear thermal landscape, making a strict thermodynamic interpretation difficult.

A comprehensive understanding of this effect will require dedicated low-temperature experiments and more advanced modeling.

# 16. Comparison of fitting strategies using different number of sampling points

In general, a two-point configuration is sufficient only when thermal contact resistances are negligible. When the thermal contact resistance becomes comparable to the intrinsic thermal resistance of the sample, at least a four-point measurement is required to properly constrain the temperature profile. In the case of sample HS1, a four-point thermal measurement revealed a small but systematic deviation, of only a few kelvin, between the measured temperature and the simulated temperature map at the coldest region of the silicon microheater (points T1 and T6 in Fig. 3a). This motivated the use of a six-point configuration, which provides a temperature map that is much closer to the experimental reality.

As shown in Figs. 3a–c, the temperature distribution obtained from the six-point analysis already reproduces the experimental data extremely well. Importantly, adding additional sampling points will not lead to any visible improvement in the quality of the fit.

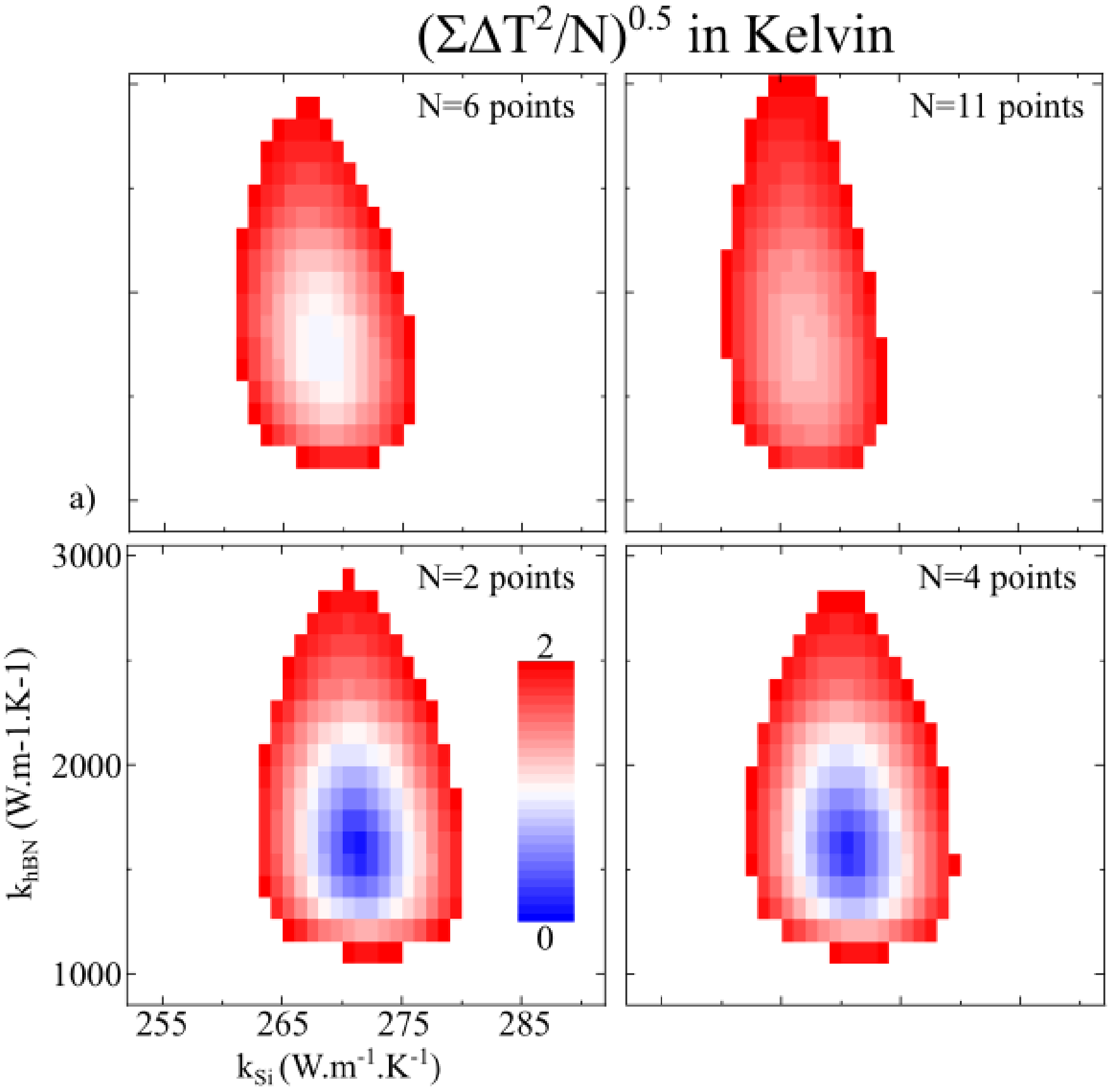

Figure S16: Standard deviation between experimental temperatures and simulated temperature for sample HS1 in function of the hBN thermal conductivity and the Silicon thermal conductivity. We plot the result for N=2,4,6 and 11 points of temperature. The white part corresponds to uncertainty above 2 degrees.

To quantitatively justify this conclusion, we show the standard deviation (in kelvin) between the experimental data and the fitted temperature map as a function of the number of sampling points (N = 2, 4, 6, and 11).

In this analysis, the thermal contact conductance was fixed to the value extracted independently (see Section S11 of the Supplementary Information). This explains why the two-point configuration can still yield a reasonable result in this specific case, as the contact conductance is not treated as a free parameter. Indeed, the thermal contact conductance cannot be reliably determined from a two-point measurement alone.

We observe that the minimum standard deviation is reached for both the four-point and six-point configurations, with a slightly shift of the minimum standard deviation, i.e the best solution. Between the four-point and six-point analyses, the optimized thermal conductivities of hBN and silicon differ by approximately 100 $W \cdot m^{-1} \cdot K^{-1}$. This difference originates from the improved constraint provided by the additional points located farther from the heater in the six-point configuration and a better fit of our whole data. However, this correction remains relatively small.

A similarly but smaller shift in the optimized parameters is observed when increasing the number of points from six to eleven, again on the order of less than 100 $W \cdot m^{-1} \cdot K^{-1}$ for the hBN thermal conductivity. This seems negligible and this confirms that the six-point configuration already captures the essential physics and provides a robust and accurate fit. Even the 4-point measurements seem accurate from this perspective.

Finally, the apparent increase in the minimum standard deviation with the number of sampling points is a generic fitting effect: while a two-point dataset can always be fitted perfectly, this is no longer true when fitting three or more points, as can be explained schematically on the Figure below. This behavior is analogous to fitting a straight line through two points versus three or more points.

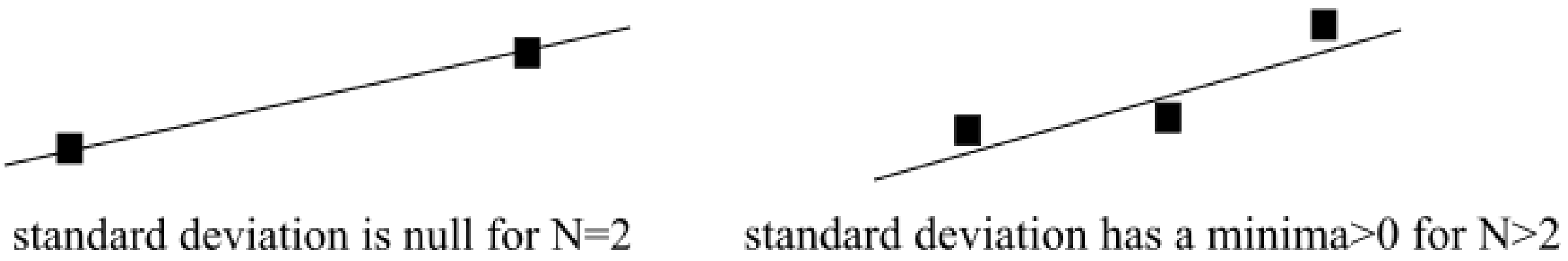

Based on this systematic analysis, we conclude that using more than six sampling points does not significantly improve the fitting quality, while increasing experimental and computational complexity. The six-point configuration therefore represents an optimal compromise between accuracy and efficiency.

## Supplementary references